\documentclass[twocolumn, prx, showpacs, english, 10pt,preprintnumbers, amsmath, amssymb, superscriptaddress, aps,longbibliography,nofootinbib]{revtex4-2}
\usepackage[dvipsnames]{xcolor}
\usepackage{graphicx}
\usepackage{amsmath,amssymb}
\usepackage{braket} 
\usepackage{hyperref}
\usepackage{gensymb} 
\usepackage{bm} 
\usepackage{lipsum} 
\usepackage{amsfonts}
\usepackage{float}
\usepackage{physics}

\usepackage{color}

\definecolor{TTH-color}{rgb}{0.0,0.0,1}

\definecolor{NM-color}{rgb}{1.0,0.0,0}

\definecolor{RO-color}{rgb}{0.5,0.5,0}

\definecolor{CH-color}{rgb}{0.5,0.5,1}

\newcommand{\gmin}{\bar g^{\,\mathrm{min}}}
\newcommand{\gemb}{\bar g^{\,\mathrm{emb}}}

\newcommand{\nodag}{{\vphantom{\dag}}}
\newcommand{\orcid}[1]{\href{https://orcid.org/#1}{\includegraphics[width=8pt]{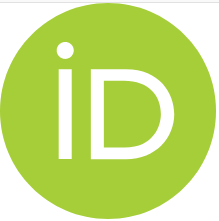}}}

\begin{document}

\title{Bipolarons and superconductivity in flat bands}

\author{Natale Matranga\orcid{0009-0009-3048-4476}}
\author{Chen-How Huang\orcid{0000-0002-1169-4429}}
\author{Tero T. Heikkilä\orcid{0000-0002-7732-691X}}
\author{Risto Ojajärvi\orcid{0000-0001-9665-6503}}

\affiliation{
    Department of Physics and Nanoscience Center, University of Jyväskylä,
    P.O. Box 35 (YFL), FI-40014 University of Jyväskylä, Finland
}

\date{\today}

\begin{abstract}
We show how electron-phonon-mediated superconductivity in flat-band systems is strongly affected by polaronic effects. Lattice vibrations dress the electrons, bind them into pairs, and determine the mobility and interactions of these pairs. Using 
a staggered Lieb lattice as an example, we show that electron-phonon coupling can induce strong pairing correlations and stabilize bipolarons in an ideal flat band, but that pair formation alone does not establish superconductivity. However, small perturbations such as band distortions or disorder can instead stabilize a superconducting phase. Hence, contrary to other correlated phases induced by direct Coulomb interactions, superconductivity needs such non-idealities. This finding helps in analyzing the conditions for different correlated states in two-dimensional materials.
\end{abstract}

\maketitle

In a flat band the electrons have no kinetic energy, and interactions dominate. Flat bands in multilayer graphene \cite{heikkila2011flatbands, shi2020electronic, zhou2021superconductivity, zhou2021half} and twisted bilayer
graphene \cite{cao2018correlated,cao2018unconvetional, yankowitz2019tuning} host a range of correlated phases, from correlated insulators and magnetism to superconductivity. Theories of flat-band superconductivity usually take the attraction that pairs the electrons to be instantaneous. An attraction of any strength then binds the whole band into pairs, and the mean-field critical temperature grows linearly with the interaction strength instead of being exponentially suppressed as in Bardeen--Cooper--Schrieffer (BCS) theory \cite{khodel1990, heikkila2011flatbands, kopnin2011high}. Phase coherence between the pairs comes from quantum geometry, with a superfluid weight proportional to the quantum metric of the band \cite{peotta2015superfluidity, torma2022review}. 
For the attractive Hubbard model projected onto a flat band with uniform pairing, the BCS state is even the exact ground state \cite{tovmasyan2016effective, peotta2015superfluidity, Huhtinen_2022, herzog2026many}. 
In most superconductors, however, the attraction is mediated by slow phonons.
What happens to flat-band superconductivity when the attraction is retarded?

In dispersive bands, retardation is described by 
the Migdal--Eliashberg theory, which extends BCS theory to frequency-dependent interactions \cite{migdal1958interaction, eliashberg1960interactions, marsiglio2020eliashberg, esterlis2017breakdown}. The theory is controlled by the small ratio $\omega/W$ between the phonon energy $\omega$ and the electronic bandwidth $W$, which suppresses vertex corrections. In a flat band this ratio diverges, making the theory uncontrolled. 
Physically, Migdal--Eliashberg theory fails because the electrons form polarons \cite{chubukov2026breakdown}. The electron--phonon coupling dresses each electron with a phonon cloud that hinders its motion \cite{holstein1959studies}. In a metal, the kinetic energy of the electrons resists this self-trapping, but in a flat band there is nothing to resist it, and polaronic effects are strong at any coupling. A theory of electron--phonon mediated superconductivity in a flat band must therefore start with the polarons. 

Such theory for dispersive bands is the bipolaron theory, which covers the limit opposite to Migdal--Eliashberg theory. It is controlled when the bandwidth is small compared with the pair binding energy, which makes a flat band its natural setting.
At strong coupling, polarons bind into bipolarons, which behave as hard-core bosons,
and the superconducting transition is their Bose--Einstein condensation \cite{PhysRevB.23.1796,alexandrov2007superconducting}. In the standard form of theory, however, the bipolarons move by band dispersion, which a flat band lacks. Instead, their mobility must come from the quantum geometry of the band, as for the pairs of an instantaneous attraction.

\begin{figure}[t]
    \centering
    \includegraphics[width=0.95\linewidth]{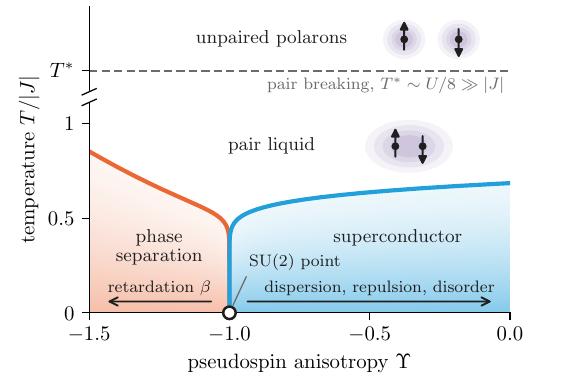}
    \caption{Sketch of the phase diagram of the staggered Lieb lattice with local electron--phonon coupling. The attractive Hubbard model lies at $\Upsilon=-1$, on the boundary between phase separation and superconductivity. Phonon retardation reduces pair hopping and enhances the attraction between pairs, pushing the system towards phase separation; band dispersion, repulsion and disorder move it back into the superconducting window. Pairs break only at $T^*\sim U\gg|J|$, leaving a wide window with preformed pairs.}
    \label{fig:introduction}
\end{figure}

In this article we combine the quantum-geometric theory of flat-band superconductivity with the bipolaron theory. We focus on the Holstein model in the isolated flat band of a staggered Lieb lattice, which is one of the simplest 2D systems with a flat band and serves as a toy model illustrating how retardation in the phonon-mediated attraction affects flat-band superconductivity. We derive a controllable low-energy theory for bipolarons, which is exact as a function of the electron--phonon coupling, and perturbative in the overlaps between the compact localized states (CLSs). The result is a hard-core boson model, which is equivalent to a spin-$\tfrac12$ XXZ model. The mass of the bosons is set by the quantum metric and increased by the phonon cloud. Within this model, all flat-band electrons are paired as bipolarons. Whether the pairs develop phase coherence or whether a density order takes over \cite{feng2020interplay} is determined by the spin-model anisotropy parameter $\Upsilon$ (see Fig.~\ref{fig:introduction}). Without retardation, the pseudospin model is an isotropic Heisenberg ferromagnet: the SU(2) point of the projected attractive Hubbard model \cite{yang1989eta, tovmasyan2016effective}, on the boundary between superconductivity and phase separation.
There all fillings are degenerate, and in two dimensions the isotropic symmetry permits no phase coherence at finite temperature, so superconductivity exists only at $T=0$ \cite{mermin1966absence, polyakov1975interaction}. 
Phonon retardation adds an attraction between the pairs and drives the system into phase separation, so pairing alone does not give superconductivity. Perturbations that tip the balance towards repulsion, such as Coulomb interaction
, a weak band dispersion, or disorder, restore the superconducting order.

The article is organized as follows: In Sec.~\ref{sec:model}, we derive the pair Hamiltonian. We project the Holstein model onto the flat band, construct the maximum-IPR Wannier basis, and eliminate the phonons to obtain a bipolaron Hamiltonian. In Sec.~\ref{sec:properties} we compute the mass and size of the bipolarons, which are set by the minimal quantum metric and the phonon dressing. In Sec.~\ref{sec:phase_transitions} we map the model to XXZ spin model and show that retardation drives the system from the SU(2) point into phase separation. In Sec.~\ref{sec:perturbations}, we study perturbations which restore superconductivity: phonon splitting, band dispersion, screened Coulomb repulsion and disorder. There we also compare our results based on the low-energy model to a variational calculation of the unprojected Holstein Hamiltonian. In Sec.~\ref{sec:Tc} we estimate the critical temperature in the superconducting phase, which is maximal at intermediate electron--phonon coupling. In Sec.~\ref{sec: discussion} we argue that our conclusions hold more generally in any ideal flat band, and discuss the implications for rhombohedral graphene.

\section{\label{sec:model} Model}
We consider the Holstein Hamiltonian on a staggered Lieb lattice,
\begin{equation}
\label{eq:holstein_hamiltonian}
    H = - \sum_{i,j,\sigma } t_{ij} c^\dagger_{i \sigma} c^\nodag_{j \sigma} + \omega \sum_{j}  b^\dagger_{j} b^\nodag_{j} + g\sum_{j }  x_{j} n_{j },
\end{equation}
where $c^\dag_{j\sigma}$ creates an electron with spin $\sigma$ on site $j$, and the hopping amplitudes are $t_{ij}$. The composite index $j = (\mathbf{r}, \alpha)$ labels the unit cell $\mathbf{r}$ and the sublattice orbital $\alpha\in\{A,B,C\}$. We set $\hbar = 1$, as well as the lattice constant $a_0 = 1$.  Each site hosts an independent Einstein phonon of frequency $\omega$, annihilated by $b_j$, whose displacement $x_j=b_j+b_j^\dagger$ couples with strength $g$ to the local electron number $n_j=n_{j\uparrow} + n_{j\downarrow}$. The phonons mediate an on-site attraction of strength $U= 2g^2/\omega$, and the Huang--Rhys factor $\beta = g^2/\omega^2=U/2\omega$ measures the degree of retardation. The limit $\beta\to0$ at fixed $U$ is the antiadiabatic or instantaneous limit $\omega\gg U$, in which the model reduces to an attractive Hubbard model, which has been studied previously in Refs.~\cite{julku2016geometric,Huhtinen_2022,penttila2025flat,tupitsyn2026numerically}.

The Lieb lattice has three orbitals per unit cell: the corner site A and two bond sites B and C. Since the lattice is bipartite with two B and C sites against one A site per unit cell, it hosts a flat band at $E=0$ with no weight on the A sites, for any values of the hoppings~\cite{sutherland1986localization, lieb1989two}. 

\begin{figure}
    \centering
    \includegraphics[width=\linewidth]{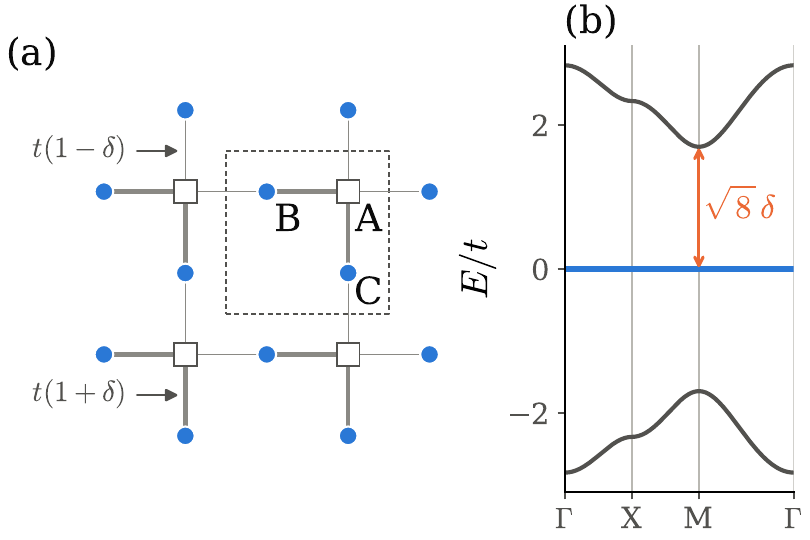}
    \caption{\textbf{(a)} Lieb lattice with staggered hopping. The dashed line identifies the unit cell. The bond width is proportional to the hopping: thick bond lines carry $t(1+\delta)$, while thin bond lines $t(1-\delta)$. \textbf{(b)} Non-interacting band structure for $\delta = 0.6$ A non-zero $\delta$ opens the gap $E_g = \sqrt{8} \delta t$.}
    \label{fig:lieb_lattice}
\end{figure}

Introducing the parameter $\delta \in ]0,1]$, we modulate the hoppings as $t(1\pm\delta)$ as shown in Fig.~\ref{fig:lieb_lattice}a. We choose the unit cell so that the A site at $\mathbf r$ connects by strong bonds $t(1+\delta)$ to the B and C sites of the same cell, at $\mathbf r- \mathbf x/2$ and $\mathbf r- \mathbf y/2$, where $\mathbf x$ and $\mathbf y$ are the vectors connecting the neighboring A sites. The bonds between the sites in different unit cells are all weak. The modulation breaks inversion symmetry and opens a gap $E_g = \sqrt{8} t \delta$ between the flat and dispersive bands, while leaving the flat band intact (Fig.~\ref{fig:lieb_lattice}b). In the unmodulated Lieb lattice, there is no band gap; the two dispersive bands touch the flat band at the M point. 

To focus on the physics of the flat band, we assume that $U,\omega \ll E_g$ so that interband processes can be neglected, and we project the Hamiltonian~\eqref{eq:holstein_hamiltonian} onto the flat-band subspace following the procedure of Refs.~\cite{bravyi2011schrieffer, tovmasyan2016effective, PhysRevResearch.5.043215}. We assume that the lower band is completely filled, the upper band is empty, and the flat band has filling $n_{\rm b}\in[0,1]$, with $n_{\rm b}=1/2$ corresponding to half filling. The projected Hamiltonian is
\begin{equation}
    \label{eq:projected_hamiltonian}
    H_{\rm FB} = \omega \sum_j b^\dagger_j b_j^\nodag + g \sum_j x_j \bar n_j,
\end{equation}
where the sum over $j$ runs over the B and C orbitals only: the flat band has zero weight on the A sites, so they do not appear in the projected theory. The purely electronic part vanishes because the flat band lies at zero energy. Here, $\bar n_j=\sum_\sigma\bar c^\dagger_{j\sigma}\bar c_{j\sigma}^\nodag$ is the projected density, defined in terms of projected creation and annihilation operators $\bar c_{j\sigma}=\sum_lP_{jl}c_{l\sigma}$, where $P_{jl}$ is the real-space flat-band projector. These operators obey non-canonical anticommutation relations $\{\bar c_{i \sigma}^\nodag, \bar c^\dagger_{j \sigma'} \} = P_{ij} \delta_{\sigma \sigma'}$. As a consequence, projected densities on different sites do not commute, $[\bar n_i \, , \, \bar n_j] \neq 0$. Thus, although Eq.~\eqref{eq:projected_hamiltonian} might appear fully local, it is not; this nonlocality becomes more explicit once we transform to an orthonormal basis.

\subsection{Construction of the basis}
\begin{figure}
    \centering
    \includegraphics[width=\linewidth]{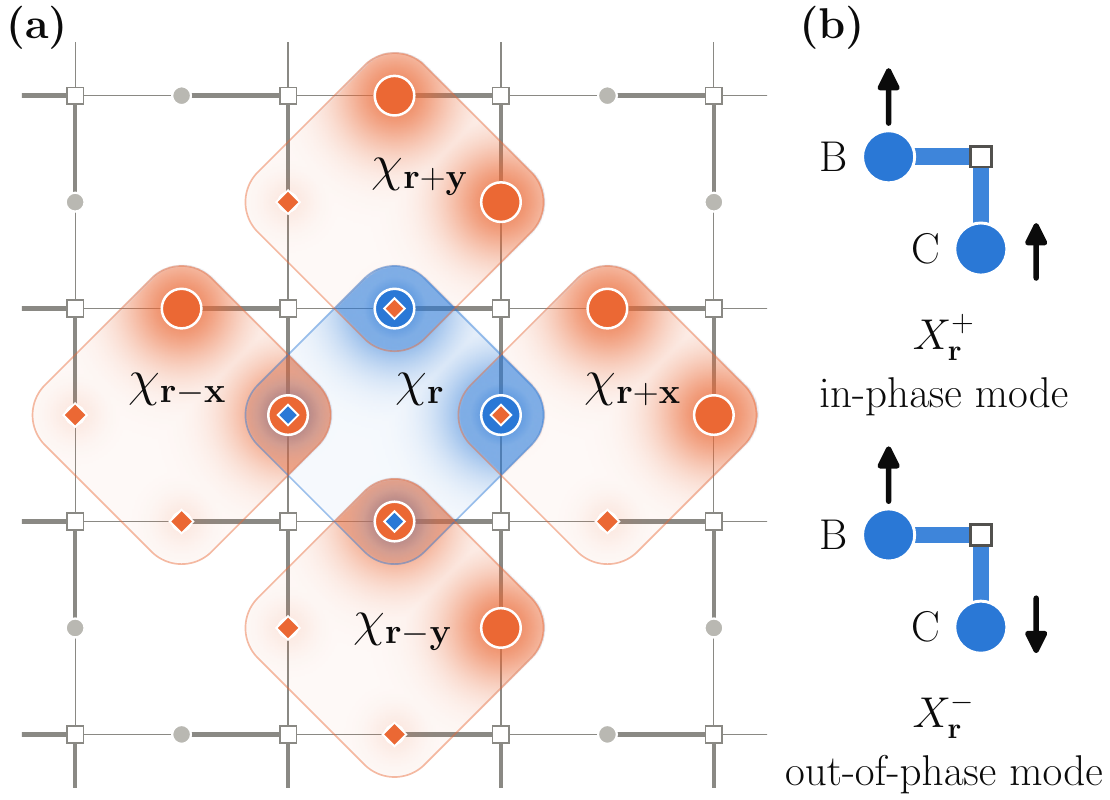}
    \caption{\textbf{(a)} Compact localized state $\chi_{\mathbf r}$ (blue) and its four neighbors (red). A CLS is confined to a single plaquette. It has a large amplitude on its two big sites (blue and red circles), which are joined by two strong bonds, and small amplitude on its two small sites (diamonds), which are joined by two weak bonds. Neighbouring CLSs overlap on a site where one has a large amplitude and the other a small one. \textbf{(b)} The phonon modes of unit cell $\mathbf{r}$. }
    \label{fig:CLS}
\end{figure}

In real space, the flat band is spanned by compact localized states (CLSs), one per unit cell. These are flat-band eigenstates confined to a single plaquette, an elementary square with A sites at its four corners (Fig.~\ref{fig:CLS}a). 
Their amplitudes on the A sites vanishes by destructive interference of the hops from the neighbouring B and C sites. The CLS $\chi_{\mathbf{r}}$ of unit cell ${\mathbf{r}}$ lives on four sites. Its two big sites, with large amplitude, are the B and C sites joined by strong bonds to the A site of cell ${\mathbf{r}}$. Its small sites are the other B and C sites in the plaquette, which belong to the unit cells $\mathbf r-\mathbf x$ and $\mathbf r-\mathbf y$, and carry a smaller amplitude. Neighbouring CLSs $\chi_{\mathbf r}$ and $\chi_{\mathbf s}$ overlap on the shared site, where one is small and other is big, so they are not orthogonal: $\braket{\chi_{\mathbf r}}{\chi_{\mathbf s}}=\eta/4$, with $\eta= (1-\delta^2)/(1+\delta^2)$. The CLS amplitudes and overlaps are derived in App.~\ref{app:cls}.

We assume $\eta \ll 1$ and take it as an expansion parameter. It controls the overlap between neighboring unit cells, and is a measure of quantum geometry, as discussed in App.~\ref{sec:quantum_metric}. The limit $\eta = 0$ ($\delta = 1$) describes a trivial flat band where the wavefunction is entirely contained in the unit cell, forming isolated trimers that do not overlap with the neighboring unit cells. As $\eta$ grows, overlaps among unit cells become non-zero. When $\delta>0$, the flat band admits an exponentially localized Wannier basis. The band touching at $\delta=0$ represents a singularity which obstructs exponentially localized states built out of only flat band eigenstates~\cite{rhim2019classification}. Due to a symmetry under $\delta\to1/\delta$ in the projected model (App.~\ref{app:inversion}), any gauge-invariant quantity calculated from Eq.~\eqref{eq:projected_hamiltonian} must be an even function of $\eta$. Below, we mostly work in the small $\eta$ limit, but in Sec.~\ref{sec:gaussian} we also consider a variational approach which can be used at arbitrary $\delta$ and without the flat-band projection \cite{companion}.

Neither the CLSs nor the projected operators $\bar c_{j\sigma}$ form an orthonormal basis: the latter are overcomplete, two per unit cell for one flat-band state. We therefore transform to an orthonormal basis, with one Wannier orbital $w_{\mathbf{r}}$ per unit cell and canonical operators $d^\dagger_{{\mathbf{r}}\sigma} = \sum_j w_{\mathbf{r}}(j)\, \bar c^\dagger_{j\sigma}$. In this basis the projected density $\bar n_j$ splits into a diagonal part, which couples the phonon displacement $x_j$ to the occupations of the Wannier orbitals, and an off-diagonal part, which couples $x_j$ to transitions between orbitals that overlap on site $j$. 

Below, our strategy is to treat the diagonal part exactly and the off-diagonal part as a perturbation. Therefore, we fix the Wannier gauge by choosing the Wannier function with the largest inverse participation ratio, minimizing the off-diagonal part. To first order in $\eta$, this criterion gives a Wannier function (App.~\ref{app:wannierIPR})
\begin{equation}
w_{\mathbf r}=\chi_{\mathbf r}-\frac\eta4\sum_{\mathbf n \in \{\mathbf{x}, \mathbf{y}\} }\chi_{{\mathbf r}-{\mathbf n}}.\label{eq:wannier}
\end{equation}
The tails are one-sided: to this order in $\eta$, $w_{\mathbf r}$ extends beyond $\chi_{\mathbf r}$ only in the $-\mathbf x$ and $-\mathbf y$ directions.

\subsection{Polarons}
\label{sec:polarons}

To see how the phonons dress the flat-band electrons, we write the projected Hamiltonian~\eqref{eq:projected_hamiltonian} in the Wannier basis~\eqref{eq:wannier},
\begin{equation}
\begin{split}
H_{\rm FB}&= \omega \sum_{{\mathbf r},\pm} b^{\pm\dagger}_{\mathbf r} b^{\pm\nodag}_{\mathbf r} +\frac g{\sqrt2}\sum_{\mathbf r} X^+_{\mathbf r} \tilde N_{\mathbf r}\\
&+\tilde t\sum_{{\mathbf r},\sigma}\sum_{{\mathbf n}\in\{\mathbf x, \mathbf y\}}\epsilon_{\mathbf n} X^-_{\mathbf r}\big(d^\dagger_{{\mathbf r}+{\mathbf n},\sigma}d_{{\mathbf r}\sigma}^\nodag+{\rm h.c.}\big),\label{eq:dimer}    
\end{split}
\end{equation}
where $b_{\mathbf r}^{\pm} = (b_{{\mathbf r},B} \pm b_{{\mathbf r},C})/\sqrt{2}$ are the in-phase and out-of-phase combinations of the B and C phonons of cell $\mathbf r$, with displacements $X_{\mathbf r}^{\pm} = (x_{{\mathbf r},B} \pm x_{{\mathbf r},C})/\sqrt{2}$ [Fig.~\ref{fig:CLS}(b)]. The two modes play different roles. The in-phase mode $X^+$ has a Holstein coupling to the charge of its cell,
\begin{equation}
\tilde N_{\mathbf r}=\Big(1-\frac{\eta^2}8\Big)N_{\mathbf r}+\frac{\eta^2}{16}\sum_{\mathbf n\in\{\mathbf x, \mathbf y\}}N_{\mathbf r+\mathbf n},
\end{equation}
where $N_{\mathbf r} = \sum_\sigma d^\dagger_{{\mathbf r}\sigma} d_{{\mathbf r}\sigma}$ is the occupation of Wannier orbital ${\mathbf r}$. $\tilde N_{\mathbf r}$ counts the electrons on cell $\mathbf r$, including the tails of the neighboring Wannier orbitals. The out-of-phase mode $X^-$ assists the hopping between neighbouring Wannier orbitals, with amplitude $\tilde t={g\eta}/{4\sqrt2}$ and signs $\epsilon_{{\mathbf x}}=-1$, $\epsilon_{{\mathbf y}}=+1$; without phonons the electrons would be fully localized. Both $\tilde t$ and the $\eta^2$ terms of $\tilde N_{\mathbf r}$ are a consequence of quantum geometry: a band with a nonzero quantum metric cannot be built from orbitals confined to single cells (App.~\ref{sec:quantum_metric}). The local part of Eq.~\eqref{eq:dimer} is expanded to second order in $\eta$, and the non-local part to first order. This captures every term of the pair Hamiltonian of Sec.~\ref{sec:pair} to second order in $\eta$.

The Holstein coupling gives rise to an on-site attraction which binds the flat-band electrons as pairs. To see this, we perform a Lang--Firsov transformation \cite{lang1963kinetic} which eliminates the linear coupling between the electron density and $X^+$ (App.~\ref{app:LF}). This decoupling is partial, as the coupling to $X^-$ remains. 
The Hamiltonian becomes
\begin{align}
    &\tilde H  = H_{\rm ph} - \frac U4\sum_{\mathbf r} \tilde N_{\mathbf r}^2 \label{eq:HLF}\\
    & + \tilde t\sum_{\mathbf r}\!\!\sum_{{\mathbf n}\in \{{\mathbf x},{\mathbf y}\},\sigma}\!\!\epsilon_{\mathbf n}X^-_{\mathbf r}\Big(d^\dagger_{{\mathbf r}+{\mathbf n},\sigma} d^\nodag_{{\mathbf r}\sigma} \, e^{\gamma(B_{{\mathbf r}+{\mathbf n}}-B_{\mathbf r})}+{\rm h.c.}\Big),\nonumber
\end{align}
where the free phonon Hamiltonian is unchanged, and $B_{\mathbf r}=(b^+_{\mathbf r})^\dag - b^+_{\mathbf r}$ generates the displacement of the in-phase phonon. The transformed operators $d^\dagger_{{\mathbf r}\sigma}$ describe polarons, electrons dressed with a phonon cloud. The cloud size is set by $\gamma = \sqrt{\beta/2}$ and vanishes at the instantaneous limit.

\subsection{Pair Hamiltonian}
\label{sec:pair}

Two polarons can lower their energy and bind together as bipolarons by sharing their phonon cloud. The energy of an orbital with occupation $N_{\mathbf r}$ is $E(N_{\mathbf r})= -\frac U 4 N_{\mathbf r}^2$. If two polarons with opposite spins share the same orbital, the total energy is $-U$ against $-U/2$ that they would have on separate orbitals. In the trimerized limit $\eta=0$, the pair binding energy is the difference $E_b = -U/2$. Two well--separated energy scales allow for a controlled low-energy theory for the pair dynamics. The largest scale in Eq.~\eqref{eq:holstein_hamiltonian} is the band gap $E_g$, which the projection sends to infinity. The binding energy $E_b$ sets the next scale, separating the unpaired polarons from the degenerate pair manifold $P^\dagger_{\mathbf{r}}|0\rangle$, where $P^\dagger_{\mathbf{r}}=d^\dagger_{\mathbf{r}\uparrow}d^\dagger_{\mathbf{r}\downarrow}$ is the pair creation operator. The operators $P^\dag_{\mathbf r}$ are bosonic with a hard-core constraint, since there can be only one pair per orbital.

This degeneracy is broken by virtual processes enabled by the phonon-assisted hopping term in Eq.~\eqref{eq:HLF}. These processes, which proceed through states with unpaired polarons, make the pairs mobile and provide an interaction between them. To second order in perturbation theory (App.~\ref{app:SW}), the pair dynamics is described by
\begin{equation}
H_{\rm b} = 
J \sum_{\langle \mathbf{r},\mathbf{r}'\rangle} \left(P^\dagger_{\mathbf{r}} P_{\mathbf{r}'} + {\rm h.c.} \right) + V \sum_{\langle {\mathbf{r}},{\mathbf{r}'}\rangle} n_{\mathbf{r}} n_{\mathbf{r}'}.
\label{eq:pair_hamiltonian}
\end{equation}
Here $J=- \frac{U \eta^2}{32} f(\beta)$ is the pair hopping amplitude, $V=-\frac{U \eta^2}{16}\left[2 - h(\beta)\right]$ is the nearest-neighbor interaction strength between the pairs,  $n_{\mathbf r}$ is the pair number operator, and $f(\beta)$ and $h(\beta)$ are Franck--Condon overlap factors arising from phonons \cite{alexandrov2007superconducting, han2020strong}, which equal unity without retardation. We discuss them below and derive them in App.~\ref{app:matrix_elements}.

Two virtual processes contribute to Eq.~\eqref{eq:pair_hamiltonian}. In the pair-hopping process, which contributes to $J$, one polaron from a pair hops to the neighboring site and emits an $X^-$ phonon, then the second polaron follows and absorbs the phonon. In the return process, one polaron hops out and then hops back to the original site, emitting and absorbing an $X^-$ phonon. This lowers the pair's energy, but the process is blocked when the neighboring site is occupied by another pair, which produces a repulsive contribution to $V$. There is also an attractive contribution to $V$ from the $\eta^2$ terms of $\tilde N_{\mathbf r}$: the cross term $N_{\mathbf r}N_{\mathbf r+\mathbf n}$ in $\tilde N_{\mathbf r}^2$ of Eq.~\eqref{eq:HLF} lowers the energy of neighboring pairs. This is a static process, and carries no Franck--Condon factor. Both the pair-hopping and return process proceed through a virtual state with energy $\Delta E\geq\omega(1+\beta)$, and the expansion parameter is $\tilde t/\Delta E < \eta/8\sqrt 2$. The magnitude of the retardation $\beta$ does not limit the validity of the theory at this order. 

The functions $f$ and $h$ are the phonon overlaps of the intermediate state with the initial and final states, and differ between the two processes. In the pair-hopping process, the phonon vacuum is displaced by $\gamma$ twice in the same direction, and at large $\beta$, the pair hopping is exponentially suppressed by $f \propto e^{-2\beta}$. In the return process, the phonon vacuum is displaced in opposite directions, and $h \propto 1/2\beta$.

The derivation assumes that there are no thermal phonons, so the Hamiltonian~\eqref{eq:pair_hamiltonian} is only valid at temperatures $T\ll\omega=U/2\beta$. At small $\eta$, this holds throughout the superconducting phase, since the transition temperature is of order $\eta^2\omega$ (Sec.~\ref{sec:Tc}). Thermal phonons would further suppress the Franck--Condon overlaps of the coherent hopping and enable an incoherent hopping process \cite{holstein1959studies}.

\section{\label{sec:properties} Bipolaron mass and size}
The pair band is obtained by transforming Eq.~\eqref{eq:pair_hamiltonian} into momentum space. Expanding the pair dispersion around the bottom of the band we find $E(\mathbf{Q}) \approx E_{\mathbf{Q}= \bf 0} + |J| Q^2$. The pair mass, to $\mathcal{O}(\eta^2)$, is then
\begin{equation}
    M^{-1} (\beta) = 2 |J(\beta)| = U \gmin f(\beta).
\end{equation}
Here $\gmin$ is the minimal quantum metric: the Brillouin-zone average of the flat-band quantum metric for the orbital positions that minimize its trace \cite{Huhtinen_2022} (App.~\ref{sec:quantum_metric}).
The link between the effective mass of a pair in a flat band and quantum geometry has been already addressed in local Hubbard models \cite{torma2018quantum, Huhtinen_2022, herzog2026many}. Our result matches what is found in these earlier studies once we consider the instantaneous limit, for which $f(\beta \to 0) = 1$. Increasing $\beta$ makes the pair heavier, as expected from previous studies on the Holstein bipolaron \cite{han2020strong}.

\begin{figure}
    \centering
    \includegraphics[width=\linewidth]{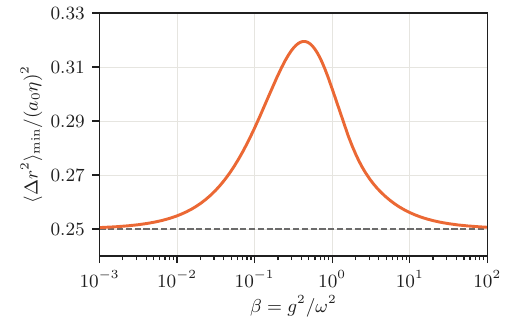}
    \caption{Mean-square size of a pair in the minimal gauge as a function of $\beta$. Here $a_0$ is the lattice constant. The bipolaron size grows with retardation up to a maximum, and then decreases again. The horizontal dashed line identifies the value of the pair size in the two limits mentioned in the main text.}
    \label{fig:pair_size_figure}
\end{figure}

The pair size is also affected by retardation. For a two-electron state we compute its average size $\langle \Delta r^2 \rangle = \bra{\Psi} (\hat{\mathbf{r}}_1 - \hat{\mathbf{r}}_2)^2 \ket{\Psi}$, where $\Psi$ is a two-electron wavefunction dressed by 
phonons. 
In Appendix \ref{app:pair_size} we find that in the minimal gauge it takes the form
\begin{equation}
    \langle \Delta r^2 \rangle_{\rm min} = \frac{\eta^2}{4} [1 + \beta (S_+ (\beta) + S_- (\beta))],
    \label{eq:size_main_text}
\end{equation}
illustrated in Fig.~\ref{fig:pair_size_figure}. Here $S_\pm(\beta)$ are integral functions defined in Eq.~\eqref{eq:S_1_S_2}. 
In the instantaneous limit $\omega \gg \infty$ the pair size is entirely determined by the gauge-invariant spread of the two-body state, given by $\langle \Delta r^2 \rangle_{\rm min} = 2 \mathrm{Tr}\,\gmin$ \cite{iskin2025pair, ying2026flat}. In the opposite limit, $\omega \ll 0$, the bipolaron self-traps and its size tends to the same minimal value. Between these two limits the size develops a maximum for $\omega \simeq U$ 
. This increased spread comes from virtual return processes, in which one electron briefly leaves the pair. The weight of this process is $\tilde t^2 / \Delta E^2 = \frac{U \omega}{ (\omega + U/2)^2}$, which vanishes at both limits.

\section{\label{sec:phase_transitions} Phase transitions}

Mapping the pair Hamiltonian~\eqref{eq:pair_hamiltonian} onto a spin model provides a convenient language to discuss the competition between different phases.
With the Matsubara--Matsuda mapping \cite{matsubara1956lattice, matsuda1957lattice}, $P^\dagger_{\mathbf r}\rightarrow S^+_{\mathbf r}$, $n_{\mathbf r}\rightarrow S^z_{\mathbf r}+\frac12$, or equivalently Anderson's pseudospin representation in a local basis \cite{anderson1958random}, Eq.~\eqref{eq:pair_hamiltonian} becomes the spin-$\frac12$ XXZ model on a square lattice,
\begin{equation}
\begin{aligned}
    H_{\rm spin} - \mu \sum_{\mathbf r} n_{\mathbf r}
     = -2 |J| &\sum_{\langle \mathbf r,\mathbf r'\rangle} \big( S^x_{\mathbf r} S^x_{\mathbf r'} + S^y_{\mathbf r} S^y_{\mathbf r'} \big) + \\
     + V &\sum_{\langle \mathbf r,\mathbf r'\rangle}S^z_{\mathbf r} S^z_{\mathbf r'} -\mu \sum_{\mathbf r} S^z_{\mathbf r}, 
\end{aligned}
\label{eq:xxzspin}
\end{equation}
where we measure the chemical potential from its value at half filling $n_{\rm b}=\frac12$, so that it acts as a magnetic field along $z$. The in-plane coupling $-|J|$ is ferromagnetic and the hard-core constraint is imposed by the spin-$\frac12$ algebra.

The in-plane and out-of-plane spin components describe the two ways the pairs can order. A uniform $\langle S^z_{\mathbf r}\rangle = \langle n_{{\mathbf r}}\rangle - \frac12$ means uniform filling, while a modulated $\langle S^z_{\mathbf r}\rangle$ corresponds to a density order. An antiferromagnetic modulation of $\langle S^z_{\mathbf r}\rangle$ corresponds to a checkerboard solid with density alternating between the orbitals. A non vanishing expectation value in the in-plane direction $\langle S^-_{\mathbf{r}}\rangle = \langle P_{\mathbf{r}}\rangle$ corresponds to superfluidity. A uniform canted spin $\langle S^z_\mathbf{r} \rangle = \frac12 \cos\theta$ and $\langle S^-_\mathbf{r} \rangle = \frac 1 2 e^{-i\phi} \sin\theta$ gives the mean-field pair amplitude $|\langle P\rangle| = \sqrt{n_{\rm b}(1-n_{\rm b})}$.

Which phases are possible is determined by the anisotropy parameter $\Upsilon = V/{2|J|}$, the ratio between the out-of-plane coupling and the in-plane coupling. The phase diagram of the XXZ model on a square lattice is well established \cite{hebert2001quantum, schmid2002finite, batrouni2000phase}. For $|\Upsilon| < 1$, the spins prefer to lie in the $xy$ plane, and the ground state has XY order, \emph{i.e.} a pair superfluid. 
At $\Upsilon = 0$ the $z$ coupling vanishes, and the model reduces to the spin-$\frac{1}{2}$ XY model \cite{kennedy1988xy}.

For $\Upsilon<-1$ the spins order ferromagnetically along $z$. At fixed density this means phase separation into completely full and completely empty regions \cite{dang2009disorder, nguyen2022phase,companion}. For $\Upsilon>1$ the coupling favors antiferromagnetic order along $z$, which corresponds to a checkerboard solid. This order is realized only at half-filling. Away from it, the field set by $\mu$ favors a uniform magnetization, so the spins cant towards the $xy$ plane, and the superfluid extends to $\Upsilon>1$.  Close to half-filling, the system separates into checkerboard and superfluid regions \cite{batrouni2000phase, hebert2001quantum}. 

By the Mermin--Wagner theorem there is no true condensate at $T > 0$ in the easy-plane window. Instead, the system has quasi-long-range order below a Berezinskii--Kosterlitz--Thouless (BKT) temperature $T_{\rm BKT}$ \cite{harada1998kosterlitz}. For small $\eta$, pair breaking processes are exponentially suppressed at the transition temperature so that the BKT transition is determined by phase fluctuations only. Mean field gives an upper bound $T_{\rm BKT} \leq \pi |J| n_{\rm b} (1-n_{\rm b})$ for the transition temperature.

The point $\Upsilon = -1$ is of special interest, as there the spin model becomes an isotropic Heisenberg ferromagnet with an enlarged SU(2) symmetry \cite{tovmasyan2016effective}. At $T=0$ all fillings are degenerate, so the compressibility $\kappa={\rm d}n/{\rm d}\mu$ diverges. The quasi-long-range order vanishes at $T > 0$. Slightly inside the easy-plane window, at $\Upsilon = -1 + \epsilon$, the quasi-long-range order returns. For small $\epsilon$, the transition temperature grows as $T_{\rm BKT} \propto |J|/\ln(1/\epsilon)$, restoring rapidly the value it has at the XY point \cite{hikami1980phase}.

In the Lieb-lattice Holstein model $J$ and $V$ are determined by the quantum geometry and the electron--phonon retardation. The anisotropy parameter is
\begin{equation}
    \Upsilon = \frac{V}{2|J|} = - \frac{2 - h}{f} \simeq - ( 1 + 4 \beta),
\end{equation}
where the last approximation holds for $\beta\ll 1$.
Without retardation, the Holstein model sits exactly at the ferromagnetic SU(2) point $\Upsilon=-1$. In this limit, it reduces to an attractive Hubbard model, whose ground states are the $\eta$-pairing states \cite{yang1989eta} of the flat band \cite{tovmasyan2016effective,herzog2026many}. Any retardation pushes it into phase separation: the factor $f(\beta)$ suppresses the pair hop $|J|$ and $h(\beta)$ weakens the repulsive part of $V$ that comes from blocked-return processes, while the static attraction in $V$ is independent of $\beta$. Both effects strengthen the attraction relative to the pair hopping.

To stabilize a uniform superfluid, an additional easy-plane anisotropy $\epsilon$ is thus needed to shift $\Upsilon$ into the easy-plane window. This can be provided by many different perturbations, as studied below.

\section{\label{sec:perturbations} Perturbations to the Holstein model}

\subsection{\label{sec:phonon_splitting} Phonon splitting}

The form of the electron--phonon coupling and the phonon dispersion strongly affect the phase diagram and the properties of the bipolarons. To emulate some of the effects of dispersive phonons, we now relax the assumption of a single Einstein frequency and assume that the $X^\pm$ phonons have different frequencies $\omega_\pm$ and couple to the electrons with different strengths $g_\pm$. This gives different Huang--Rhys factors $\beta_\pm = g_\pm^2/\omega_\pm^2$ and interaction strengths $U_\pm = 2g_\pm^2/\omega_\pm$.

The Lang--Firsov and Schrieffer--Wolff transformations go through as before. The resulting coefficients show which phonons are responsible for which effect. The pair binding and the other static energies come from the $X^+$ phonons and are therefore proportional to $U_+$. The bipolaron moves by $X^-$-assisted hopping, so its hopping amplitude is proportional to $U_-$. The static and dynamic parts of the bipolaron interaction are proportional to $U_+$ and $U_-$, respectively:
\begin{equation}
    J = -\frac{U_-\nu}{4} f(\beta_+, r),\quad
    V = -U_+\nu + \frac{U_-\nu}{2} h(\beta_+, r),
\end{equation}
where $r = \omega_-/\omega_+$ and the phonon dressing functions $f$ and $h$ generalize those of the single-mode model. Their form is given in App.~\ref{app:split}. To order $\eta^2$, parameter $\beta^-$ does not appear in the pair model.

\begin{figure*}
    \centering
    \begin{minipage}[t]{0.45\textwidth}
        \centering
        \sbox0{\includegraphics[height=5.6cm]{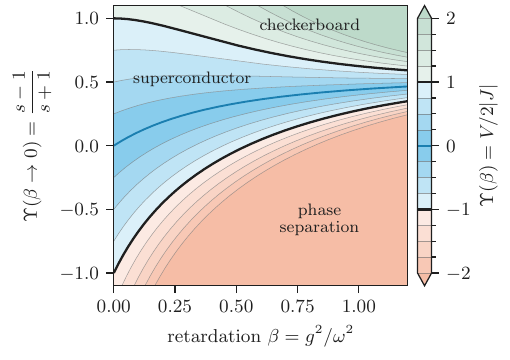}}%
        \usebox0\llap{\makebox[\wd0][l]{\raisebox{5.45cm}{\textbf{(a)}}}}
    \end{minipage}\hfill
    \begin{minipage}[t]{0.54\textwidth}
        \centering
        \sbox0{\includegraphics[height=5.6cm]{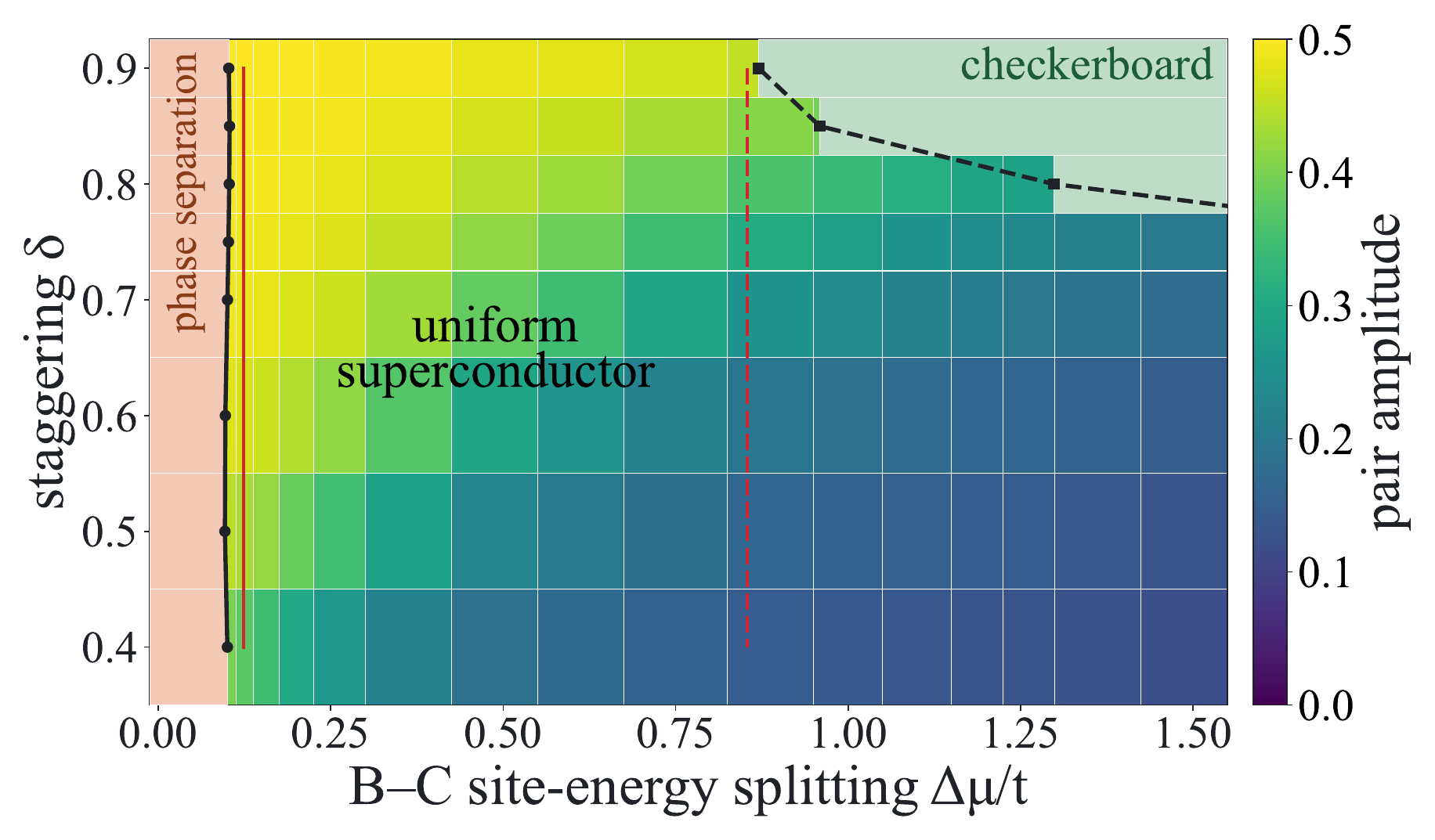}}%
        \raisebox{0.13cm}{\usebox0}
        \llap{\makebox[\wd0][l]{\hspace{-0.35cm}\raisebox{5.45cm}{\textbf{(b)}}}}%
    \end{minipage}
    \caption{\textbf{(a)} Phase diagram of the pair model at $T=0$ and half filling, as a function of retardation $\beta$ and the anisotropy at zero retardation, $\Upsilon(\beta\to0)$. The parameter $s$ is the ratio of the dispersive to the quantum-geometric pair hopping at $\beta\to0$. Colors show the pseudospin anisotropy $\Upsilon(\beta)$, and thick lines mark the phase transitions at $\Upsilon=\pm1$. In this model the dispersive band is assumed to be narrow compared to $U$ for all $s$.
    \textbf{(b)} Phase diagram of the half-filled Lieb lattice on $6\times6$ cells at 
    $U/t=0.25$ and $\beta=0.25$. Black solid and dashed lines are the phase boundaries derived from the variational method of App.~\ref{app:Gaussian}. The color map shows the pair amplitude $|\langle c_\downarrow c_\uparrow\rangle|$ of the uniform SC state per cell. Red lines: $\Upsilon=-1$ (solid) and $\Upsilon=+1$ (dashed) of the pair model.}
    \label{fig:Upsilon_vs_beta}
\end{figure*}

In the instantaneous limit $\beta_+ \to 0$ the split phonons mediate, besides the modified on-site attraction with strength $\tfrac12(U_-+U_+)$, an interaction $\tfrac12(U_- - U_+)\, \bar n_{i,B} \bar n_{i,C}$ between the B and C sites of each trimer. This breaks the $\eta$-pairing symmetry and moves the instantaneous limit away from the SU(2) point. For $\beta_+ \to 0$ the anisotropy parameter becomes $\Upsilon = 1 - 2{U_+}/{U_-}$, making the superconductor stable against phase separation when $U_- > U_+$. In Lieb lattice, interband corrections soften the phonon modes and reduce the anisotropy from retardation (App.~\ref{app:interband}). However, due to the bipartiteness of the lattice, these interband corrections vanish at the instantaneous limit $\beta\to0$, and never make $\Upsilon$ larger than $-1$.

Other modifications to the phonon model, such as acoustic phonons, can have a more fundamental effect on the bipolaron properties, as they can make the pairing nonlocal and generally produce lighter bipolarons \cite{devreese2009frohlich}.

\subsection{\label{sec:dispersion} Dispersive perturbations}

Compact localized states and the perfect flatness of the low-energy electron band are enabled by destructive interference in the lattice. Perturbations that spoil this interference generate a finite dispersion. Here we analyze a potential that splits the energies of the $B$ and $C$ sites. We first assume the perturbation is weak compared to the pair binding energy, so that the band is quasi-flat, and the physics remains that of tightly bound pairs. We then relax this condition and study the system numerically with a variation method. This lets us describe the crossover from tightly bound pairs to a more BCS-like pairing, in which only the electrons near the Fermi surface are paired.  

Other perturbations that break the flat band condition include next-nearest-neigbor hopping between B and C sites. Besides modifying the pseudospin anisotropy $\Upsilon$, such terms can generate new pair-hopping processes that break the symmetries of the pair Hamiltonian \eqref{eq:pair_hamiltonian}.

\subsubsection{B--C site energy splitting}

Consider a potential $\Delta\mu$ that splits the B and C site energies. In the Wannier basis, this term becomes a hopping between neighbouring Wannier orbitals, similar in form to the $X^-$-phonon-assisted hopping:
\begin{equation}\label{eq:Hsplit}
    H_{\rm split} = \tau \sum_{\mathbf{r}}\sum_{\mathbf{n}, \sigma} \epsilon_{\mathbf{n}} \left( d^\dag_{ \mathbf{r} + \mathbf{n} \sigma} d^\nodag_{ \mathbf{r} \sigma} + \text{h.c.} \right),
\end{equation}
where $\tau=\eta\Delta\mu/8$. The phonons dress this hopping, and through Schrieffer--Wolff transformation it changes the pair Hamiltonian by $J \to J + J_\mathrm{d}$ and $V \to V + V_\mathrm{d}$, where
\begin{equation}
 J_{\rm{d}}(\beta) = -\frac{2\tau^2}{\omega} f_0(\beta),\qquad V_{\rm{d}}(\beta) = \frac{4 \tau^2 }{\omega} h_0(\beta),
\end{equation}
with the phonon dressing functions $f_0(\beta) = \int_0^1 x^{\beta-1} e^{-\beta(1+x)}{\rm{d}}x$ and $h_0(\beta) = \int_0^1 x^{\beta-1} e^{-\beta(1-x)} {\rm{d}}x$, which differ from their flat band counterparts $f$ and $h$ because no $X^-$ phonons are involved. The higher order terms from the Schrieffer--Wolff transformation can only be ignored if the band is narrow, $\tau \ll U/2$. If the bandwidth became larger than the pairing energy, a Fermi surface would emerge, and the high-energy electrons would not be bound as pairs anymore.

\begin{figure*}[t]
  \centering
  \sbox0{\includegraphics[height=5.2cm]{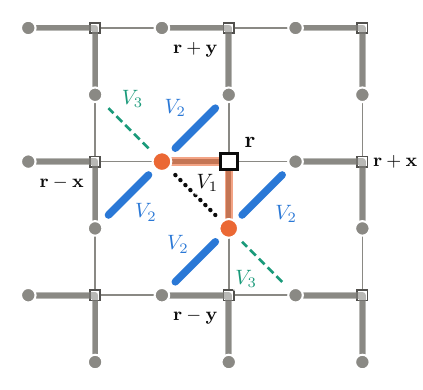}}%
  \usebox0\llap{\makebox[\wd0][l]{\raisebox{5.05cm}{\textbf{(a)}}}}\hspace{0.03\textwidth}%
  \sbox0{\includegraphics[height=5.2cm]{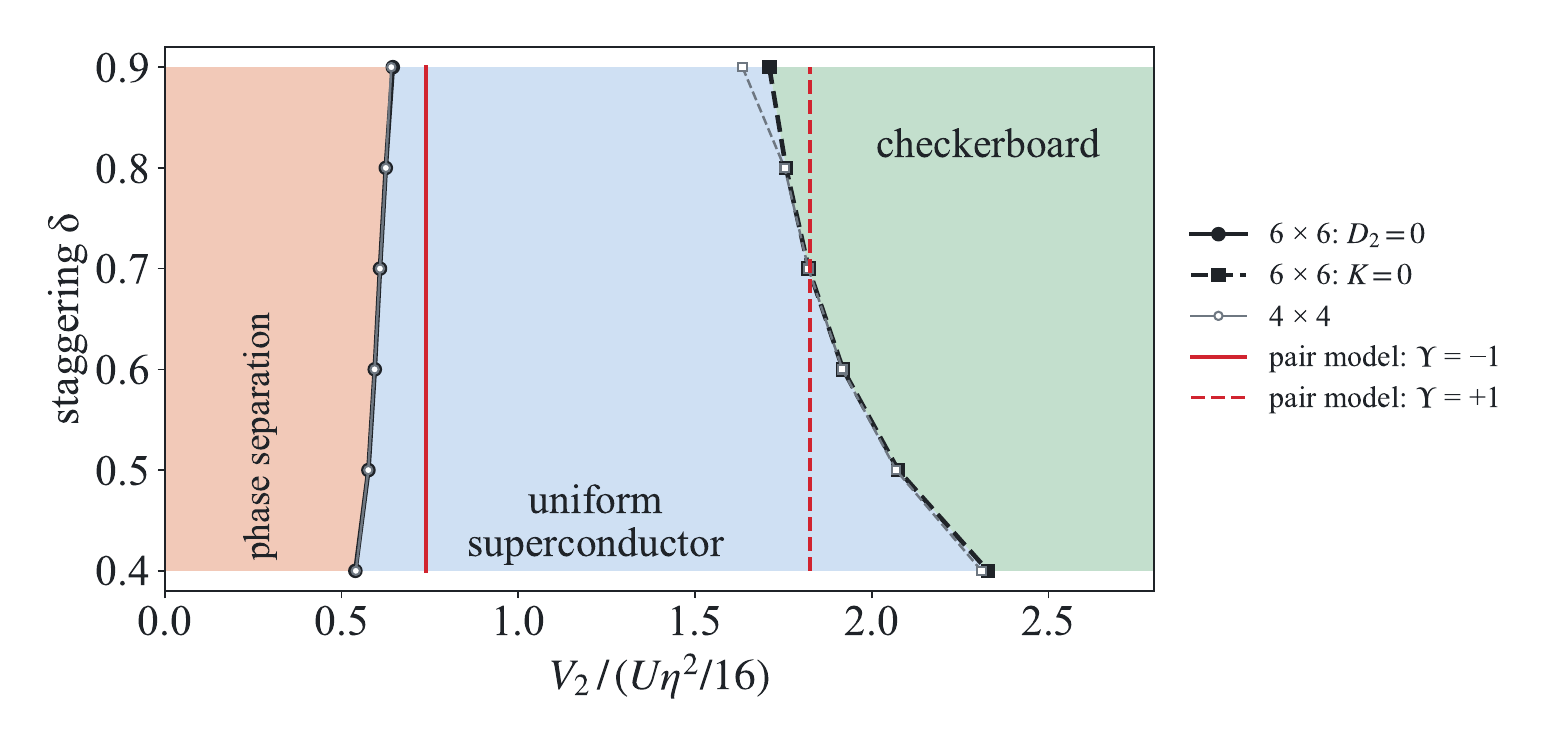}}%
  \usebox0\llap{\makebox[\wd0][l]{\raisebox{5.05cm}{\textbf{(b)}}}}%
  \caption{\textbf{(a)} Short-range components of the screened Coulomb interaction around the trimer of cell $\mathbf r$ (orange) on the Lieb lattice: $V_1$ (black dotted) between the B and C sites of the same trimer, $V_2$ (blue) between B and C sites of neighboring trimers connected by one strong and one weak bond, and $V_3$ (green dashed) between B and C sites connected by two weak bonds. \textbf{(b)} Phase diagram at half filling as a function of the staggering $\delta$ and $V_2$, for $U/t=0.25$ and $\beta=0.25$, with $V_2$ the only Coulomb term. $V_2$ is in units of $U\eta^2/16$, which equals $U\gmin$ to leading order in $\eta$. Black lines: phase boundaries from the variational calculation (App.~\ref{app:Gaussian}) on $6\times6$ cells, where the uniform superconductor becomes unstable to phase separation (circles, $D_2=0$) and to checkerboard order (squares, $K=0$). Gray lines: the same on $4\times4$ cells. Red lines: $\Upsilon=-1$ (solid) and $\Upsilon=+1$ (dashed) in the $\mathcal O(\eta^2)$ pair model, $V_2/(U\eta^2/16)=2-h\mp f$.
}\label{fig:pdv2}
\end{figure*}

At $\beta\to0$, the dispersive term alone would give $\Upsilon = V_{\rm d}(0)/2|J_{\rm d}(0)| = 1$, since the only interaction between pairs in this channel is the repulsion from blocked returns. This channel thus reproduces the standard phenomenology of bipolarons in a single band \cite{PhysRevB.23.1796, PhysRevB.24.1164, alexandrov2007superconducting}. At half filling, the pairs form an antiferromagnetic XXZ model
at the boundary between the checkerboard (charge-density-wave) and superconducting phases \cite{PhysRevB.24.1164, han2020strong}. Retardation again suppresses the pair hopping more than the interaction, which favors the density order. 

The dispersive and quantum geometric channels thus approach the easy-plane window $[-1,1]$ from opposite sides, and their combination puts the total $\Upsilon$ at $\beta\to0$ inside it:
\begin{equation}
    \Upsilon(\beta\to0) = \frac{V_{\rm q}(0) + V_{\rm d}(0)}{2|J_{\rm q}(0) + J_{\rm d}(0)|} 
    = \frac{s-1}{s+1},
\end{equation}
where $J_{\rm q}$ and $V_{\rm q}$ denote the quantum geometric pair hopping and interaction $J$ and $V$ of Eq.~\eqref{eq:pair_hamiltonian}, and  $s={J_d(0)}/{J_{\rm q}(0)}$ is the ratio of the dispersive to the quantum geometric contributions. The XY point $\Upsilon(\beta\to0)=0$ is reached when the dispersive contribution to the superfluid weight equals the quantum geometric one. As $\beta$ increases, the system leaves the easy-plane window (Fig.~\ref{fig:Upsilon_vs_beta}a). The flow is not symmetric between $s=0$ and $s\to\infty$ because the dressing functions $f_0$ and $h_0$ differ from $f$ and $h$. 

\subsubsection{\label{sec:gaussian} Variational approach}
Here we relax the assumption $\eta \ll 1$ behind the pair model and compare the model with the variational lattice calculation of App.~\ref{app:Gaussian} for $\delta$ away from $1$, at $U/t=0.25$ and $\beta=0.25$. The results are shown in Fig.~\ref{fig:Upsilon_vs_beta}b. The phase-separation boundary lies at $\Delta\mu \simeq 0.10t$ for all $0.4 \le\delta \le 0.9$ and coincides with the line $\Upsilon = -1$ of the pair model to within $0.02t$. This robustness has a simple origin. To second order in the weak inter-cell hopping, both $J$ and $V$ are proportional to $t^2(1-\delta)^2$, so that the anisotropy $\Upsilon = V/2|J|$ depends on $\delta$ only through the spectrum of a single trimer. Moreover, $\Upsilon$ varies steeply with $\Delta\mu$ where it crosses $-1$, so that corrections to $\Upsilon$ beyond second order displace the boundary only weakly. The remaining discrepancy is explained by interband corrections which renormalize the phonons (App.~\ref{app:interband}). The transition to the checkerboard state agrees reasonably with the pair model for $\delta \approx 1$, but as $\delta$ decreases beyond the validity range of the model, it moves to much larger $\Delta\mu$. However, with the chosen parameters, the transition to the checkerboard state requires $\Delta\mu \simeq t$, at which point the bandwidth $W\approx \eta\Delta\mu$ is comparable or larger than the pairing strength $U$ and the assumption of a flat band is no longer valid. In Fig.~\ref{fig:Upsilon_vs_beta}b this shows as a decrease in the pair amplitude from the ideal $1/2$ for $\Delta\mu/t > \delta$, as only the electrons near the Fermi surface participate in the pairing.

Below, we apply the variational approach to screened Coulomb interaction, where phase boundaries agree more closely with the pair model estimates.

\subsection{\label{sec:Coulomb} Screened Coulomb interaction}

Repulsion between pairs shifts $\Upsilon$ towards the easy-plane window by cancelling part of the attraction between them. Unlike the dispersive perturbations above, it leaves the electronic band flat. Physically, the Coulomb interaction penalizes charge inhomogeneity and thus suppresses phase separation. Below, we consider the on-site repulsion $V_0$ and the three inequivalent next-nearest-neighbor B--C interactions which are assumed to be repulsive (Fig.~\ref{fig:pdv2}a).

The on-site repulsion $V_0$ reduces the binding energy of a pair from $U/2$ to $(U-V_0)/2$. 
The repulsion $V_1$ between the B and C sites of the same trimer also reduces the binding energy, since the two electrons sharing the flat-band orbital repel each other. In addition, $V_1$ penalizes configurations where the charge is spread evenly over the bond, and favors those where it is displaced from one site to the other. In the instantaneous limit $\beta\to 0$, $V_1$ has the same effect on the pairs as the phonon splitting of Sec.~\ref{sec:phonon_splitting}, with
\begin{equation}
    U_\pm = U - V_0 \mp V_1.
\end{equation}
The on-site interaction $V_0$ affects both channels equally, while $V_1$ decreases the binding $U_+$ and increases $U_-$, which drives the pair hopping. In this limit, $\Upsilon = 1-2U_+/U_-$, so any $V_1>0$ makes the system easy-plane. With retardation, $V_1$ stabilizes superconductivity only above a threshold that grows with $\beta$, $V_1\gtrsim0.19\,U$ at $\beta=0.25$. This threshold is large because $V_1$ contributes to the interaction between pairs only through the $\eta^2$ Wannier tails. 

For an interaction decaying with distance, the strongest component of the interaction between pairs comes from the repulsion $V_2$ between the B and C sites of neighboring trimers, connected by one strong and one weak bond (blue lines in Fig.~\ref{fig:pdv2}a),
\begin{align}
H_{\rm C} = V_2\sum_{\mathbf r}\big[n_{B,\mathbf r+\mathbf x}\,n_{C,\mathbf r}+n_{B,\mathbf r}\,n_{C,\mathbf r+\mathbf y}\big].
\end{align}
$V_2$ joins the big sites of neighboring orbitals and gives the simplest repulsion between the pairs: in the pair model it adds directly to the nearest-neighbor interaction, $V\to V+V_2$, and leaves the pair hopping unchanged. It is more effective than $V_1$ by a factor of order $1/\eta^2$. We use it to model the short-range part of the screened Coulomb interaction between pairs. The superconductor is stable for $2-h-f<V_2/(U\eta^2/16)<2-h+f$. The remaining B--C bond $V_3$, made of two weak bonds, joins diagonally neighboring orbitals and would add a next-nearest-neighbor repulsion. We neglect it, assuming that the strong bonds are also the short ones, so that $V_3\ll V_2$. A comparable $V_3$ would lower the $V_2$ needed to avoid phase separation and frustrate the checkerboard order. Figure~\ref{fig:pdv2}b shows the phase diagram obtained with the variational approach, with $H_C$ as the only Coulomb term. 
Close to $\delta=1$ the phase boundaries agree with the pair model, up to a shift to smaller $V_2$ caused by interband processes. Interband processes also give the phase boundaries a slope linear in $1-\delta$. At order $(1-\delta)^2\simeq\eta^2$, the deviations include the $\mathcal O(\eta^4)$ corrections to $\gmin$, which grows beyond $\eta^2/16$ as $\delta$ decreases. 

\subsection{\label{sec:disorder} Disorder}

\begin{figure*}[t!]
    \centering
    \includegraphics[width=\linewidth]{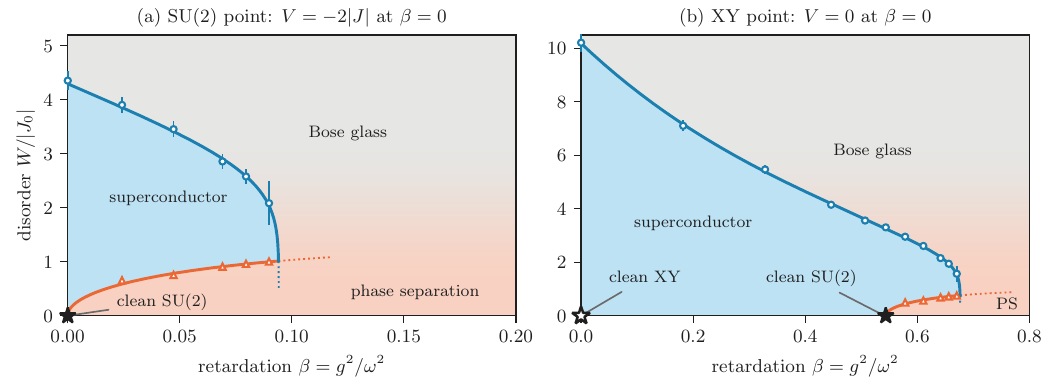}
    \caption{Phase diagram of the disordered pair model. For panel (a), the system is at the SU(2) point $\Upsilon = -1$ when $\beta\to0$ and $W=0$. For (b), we assume a dispersive contribution ($s=1$), so that the system is at the XY point $\Upsilon = 0$. The superconducting region is bounded by two curves: for (a), the lower boundary is determined by the balance between the easy-plane anisotropy from disorder and the easy-axis anisotropy from electron-phonon retardation $\beta$. For (b), the disorder-generated anisotropy adds to the already existing anisotropy and only becomes relevant at large $\beta$. The upper boundary is given by the disorder-induced suppression of the superfluid weight which drives a transition to an insulating state. The relative strength of disorder grows with increasing $\beta$ as pair hopping is suppressed.}
    \label{fig:beta-W-phase_diagram}
\end{figure*}

The effect of disorder can be studied in a simple way at small $\eta$, and we find that it has two main effects. A small amount of disorder provides easy-plane anisotropy, which stabilizes the superconducting state. However, strong disorder suppresses superfluid weight and eventually drives the system to an insulating state.

We assume uncorrelated on-site disorder in the orbital basis,
\begin{equation}
    H_{\rm dis} = \sum_{i,\sigma} \epsilon_i c^\dag_{i\sigma}c^\nodag_{i\sigma},
\end{equation}
with variance $\langle \epsilon_i^2 \rangle_{\rm dis} = W^2$. We assume  disorder that is much weaker than the pairing energy, so that the bosonic theory remains valid. We transform to the clean Wannier basis as before. The B--C symmetric combination $\epsilon^+_{\mathbf r} = \epsilon_{{\mathbf r},B}+\epsilon_{{\mathbf r},C}$ shifts the intra-orbital energies, while the antisymmetric combination $\epsilon^-_{\mathbf r} = \epsilon_{{\mathbf r},B}-\epsilon_{{\mathbf r},C}$ becomes an inter-orbital hopping, as in Eq.~\eqref{eq:Hsplit}. Disorder on A sites perturbs only the high-energy bands and drops out of the projected theory. The intra-orbital term dominates: for bipolarons the inter-orbital term is suppressed by a factor of $\eta^2 W/8U$ and by the phonon-overlap integral, and we drop it in the following.

In the pair Hamiltonian, $\epsilon^+_{\mathbf r}$ appears as a random on-site potential:
\begin{equation}
\begin{split}
H_{\rm b, disorder}&=H_{\rm b,{\rm clean}}(\beta) + \sum_{\mathbf r} (\epsilon^+_{\mathbf r}-\mu) n_{\mathbf r},
\end{split}\label{eq:xxz_dis}
\end{equation}
where $H_{\rm b,{\rm clean}}$ is the hard-core boson Hamiltonian \eqref{eq:pair_hamiltonian} and $\mu$ is fixed by the filling $n_{\rm b}$. To study the effect of disorder, we treat $J$ and $V$ here as independent parameters. 

In the pseudospin language, the intra-orbital disorder acts as a random magnetic field $h_{\mathbf r}=\epsilon^+_{\mathbf r}$ along $z$. At second order
in the disorder strength, it generates an easy-plane anisotropy $\delta\Upsilon = c W^2/J^2$, with $c\approx0.26$ from quantum Monte Carlo (App.~\ref{app:disorder}), via the random-field-induced-order mechanism \cite{wehr2006disorder, abanin2007randomness}. This favors superconductivity over density order and makes the BKT temperature nonzero at the SU(2) point $\beta\to0$. At nonzero $\beta$, disorder counters the easy-axis anisotropy from weak electron-phonon retardation, and can stabilize flat-band superconductivity.

Stronger disorder suppresses the superfluid weight \cite{ghosal2001inhomogeneous,kolavr2026superfluid}. The energy scale for this suppression is set by $J$, the only energy scale in the model. Disordered Bogoliubov--de Gennes simulations in the spirit of Ref.~\cite{ghosal2001inhomogeneous}, which include the Hartree term, show the superfluid weight falling to 5\% of its clean value at $W \approx 5|J|$. Ref.~\cite{kolavr2026superfluid} studied disorder in Lieb lattice with $\delta=1/9$. Unlike that work, we find that including the Hartree interaction matters qualitatively. As discussed in App.~\ref{app:anderson_spin}, neglecting it breaks the SU(2) symmetry of the clean system at $\beta=0$ and introduces a spurious finite compressibility $dn_{\rm b}/d\mu = 1/2U$. This favors the superconducting state over phase separation and makes the superfluid more robust against disorder.

At finite disorder, mean-field theory no longer gives the exact ground state. At strong disorder, quantum fluctuations drive a quantum phase transition from the superconductor to a Bose glass, an insulator with finite compressibility and infinite superfluid susceptibility \cite{fisher1989boson}. Quantum Monte Carlo simulations of Eq.~\eqref{eq:xxz_dis}, described in App.~\ref{app:disorder}, place this transition at $W_c \approx 5|J(\beta)|$ at the XY point, the same scale at which the mean-field superfluid weight is suppressed. $W_c$ depends only weakly on $\Upsilon$, except near the edges of the easy-plane window.

The intraorbital disorder is not affected by retardation, unlike the terms generated by virtual hops, which are dressed by phonon-overlap factors. As $\beta$ increases, those terms are suppressed and disorder grows stronger relative to them. Figure~\ref{fig:beta-W-phase_diagram} shows the phase diagram with disorder and retardation.

\section{\label{sec:Tc} Critical temperature}

\begin{figure}
    \centering
    \includegraphics[width=\linewidth]{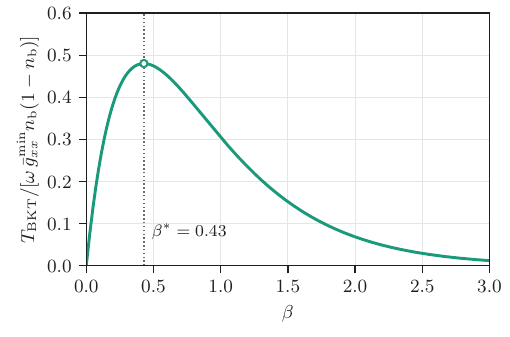}
    \caption{ Critical temperature as a function of $\beta$ at fixed $\omega$. The critical temperature develops a maximum for $\beta^* = 0.43$.}
    \label{fig:T_c}
\end{figure}

Without any perturbation, we find in Sec. \ref{sec:phase_transitions} that the system sits at the SU(2) point when $\beta \to 0$, and here superconductivity is not possible at any finite temperature. In the following we assume to have any of the perturbations described in Sec. \ref{sec:perturbations}, such that the system stays in the superfluid phase, in particular at $\Upsilon = 0$. Here the physics is given by the XY model, and the BKT temperature is bounded above by the mean field result $T_{\rm BKT} = \pi \abs{J} n_\mathrm{b} (1 - n_\mathrm{b})$. The actual value is reduced by quantum fluctuations. Plugging in the expression $|J| = \beta\omega f$, and using the fact that $\gmin_{xx} = \eta^2 / 16$ at the lowest order in $\eta$, the critical temperature becomes
\begin{equation}
    T_{\rm BKT} = \pi \gmin_{xx} n_\mathrm{b} (1 - n_\mathrm{b}) \beta f(\beta) \omega.
    \label{eq:critical_temperature_BKT}
\end{equation}
We plot the critical temperature in Eq.~\eqref{eq:critical_temperature_BKT} in Fig.~\ref{fig:T_c}a fixing the phonon frequency $\omega$. $T_c$ grows linearly at small $\beta$, develops a maximum at $\beta^* \approx 0.43$ and then decays, due to the exponential suppression in $f(\beta)$. The value of $\beta^*$ is a result based on the $\eta$ expansion, and we expect this maximum to slightly shift as we retain higher order terms.

The above assumes that the pairs stay bound up to $T_{\rm BKT}$, which holds when the superfluid weight $D_s$, which sets $T_{\rm BKT}$, is small compared with the pair binding energy $E_b$, which sets the pair breaking temperature $T_{\rm MF} \sim E_b$. 
Near the band touching the quantum metric grows and $D_s$ approaches $E_b$, so that the critical temperature is bounded by both $T_{\rm BKT}$ and $T_{\rm MF}$~\cite{hazra2019bounds} 
\begin{equation}
    T_c = \mathrm{min}(T_{\rm BKT}, T_{\rm MF}).
    \label{eq:T_C_2}
\end{equation}
This regime lies far beyond the validity range of the $\eta$ expansion, but the $\beta \to 0$ limit of the projected theory is exact. At half filling it gives $T_{\rm BKT} = \frac{\pi}{8} U \gmin_{xx}$, while the flat-band mean-field pair-breaking temperature is $T_{\rm MF} \simeq U/8$. Their ratio $\pi\gmin_{xx}$ grows only logarithmically towards the band touching and exceeds unity only for $\delta \lesssim 0.02$, so that within the projected theory $T_c$ is capped by $T_{\rm MF}$ only very close to the touching. There, however, the projection holds only at very weak coupling, since it requires $U \ll E_g$. Once the gap closes below $U$, the interaction mixes the flat band with the dispersive bands, which stop the growth of the ratio for $\delta \lesssim U/t$~\cite{Huhtinen_2022}. In the Lieb lattice, the BKT temperature thus stays below or comparable to the pair-breaking temperature. Since the pair binding energy depends only weakly on $\beta$, retardation lowers the ratio further by the factor $f(\beta)$.

\section{\label{sec: discussion} Discussion}

We have shown that in an isolated ideal flat band the electron--phonon interaction alone does not support superconductivity.  Even though pairs are formed and the overlap of Wannier tails allows their movement, retardation coming from the phonon dressing breaks the flat-band SU(2) symmetry, pushing the system into phase separation. Perturbations of the ideal flat-band Holstein model, such as phonon splitting, band dispersion, Coulomb repulsion and disorder, restore a superfluid phase.

We have derived the pair model in the $\eta$ expansion, which is controlled close to $\delta = 1$. We nevertheless expect much of its phenomenology to carry over to the projected theory at smaller $\delta$, since the separation of scales behind it, $D_s < E_b$, holds in the instantaneous limit except very close to $\delta = 0$.  The variational calculation supports this: its phase-separation boundary stays close to the pair-model prediction down to $\delta = 0.4$ (Fig.~\ref{fig:Upsilon_vs_beta}b). Retardation suppresses $D_s$ while leaving $E_b$ nearly unchanged, which further strengthens the separation of scales. As long as the band gap remains large compared to $U$, the BEC picture of tightly bound pairs thus stands. When the band gap closes, the flat band mixes with the dispersive bands. For flat bands that are not isolated but touch dispersive bands, the pure pair picture is not valid. Not all electrons are bound into pairs, and unpaired fermions remain as low-energy excitations.

Our results are based on the Lieb lattice, but we expect the lack of phonon-mediated superconductivity in ideal flat bands to hold generally: the easy-axis anisotropy comes from the non-commuting projected densities, which every flat band with nonzero quantum metric has.
Quantum Monte Carlo studies of flat bands with instantaneous interactions are consistent with the phase-transition picture presented here. In a topological flat band with some residual dispersion, on-site attraction alone gives superconductivity, while adding a weak nearest-neighbor attraction pushes the system to phase separation \cite{PhysRevB.102.201112}.  In a trivial flat band with tunable quantum metric and nearest-neighbor repulsion, charge-density-wave and supersolid phases appear \cite{hofmann2023superconductivity}, which corresponds to the $\Upsilon > 1$ side of our phase diagram. 

The mapping from the electron-phonon model to the bipolaron model in a flat band complements the theory of bipolarons in single-band systems \cite{alexandrov2007superconducting}. Unlike single-band bipolarons, which lie close to charge-density-wave order, flat-band bipolarons lie close to phase separation, because the Wannier overlaps add a static attraction between the pairs. Other boson-mediated mechanisms have also been suggested to lead to superconductivity, such as plasmons \cite{micnas1990superconductivity} or spin fluctuations \cite{chubukov2008spin}. The structure of these boson-mediated interactions is similar to the one considered here. This suggests that the procedures used here could be extended to these other cases, and a similar phenomenology is likely to arise. 

A system where the band flatness can be tuned in situ and which hosts different correlated phases is few-layer rhombohedral graphene \cite{zhou2021superconductivity,choi2025superconductivity,han2025signatures}. There, the bandwidth of the surface flat bands can be tuned with an electric field \cite{jiang2026ideal}, and at an optimal field the band can be almost ideally flat. Our results suggest a rule for the competition between phases driven by the direct Coulomb interaction, such as magnetism, and those driven by retarded interactions, such as superconductivity: the former can be optimized at ideal flat bands, whereas the latter require deviations from the ideal conditions. This rule is complementary to that related with the doping dependence of the mean-field order parameters in particle-particle and particle-hole channels \cite{lothman2017universal} in flat-band systems.

\section*{Acknowledgements}

This work is part of the Finnish Centre of Excellence in Quantum Materials (QMAT) and the SuperC collaboration, supported by the Keele foundation and the Jane and Aatos Erkko foundation. We acknowledge the financial support of the Finnish Ministry of Education and Culture through the Quantum Doctoral Education Pilot Program (QDOC VN/3137/2024-OKM4) and the Research Council of Finland through DYNCOR, Project Number 354735 and through the Finnish Quantum Flagship, Project Number 359240.

\section*{Data availability}

The code used to generate the numerical results and figures is available at \url{https://gitlab.jyu.fi/jyucmt/bipolarons-sc-flat-bands/}.

\section*{AI use disclosure}

We used Claude Opus 5.5 for the analytical expansions, in visualization, and to write the codes for the disorder calculations. The output was checked by the authors by working through the derivations, and by checking that the results reduce to known limits. The authors take full responsibility for the content of this article.

\appendix

\section{\label{app:compact_localized_states} Wannier basis and projected Hamiltonian}

In this appendix we derive the Hamiltonian~\eqref{eq:dimer}. Starting from the CLSs that span the flat band, we construct the maximum-IPR Wannier basis to first order in $\eta$, and write the electron--phonon Hamiltonian in this basis. We then describe the relation between $\eta$ and the quantum metric of the flat band, and finally how the symmetry $\delta \to 1/\delta$ removes the odd orders from the $\eta$ expansion.

\subsection{Compact localized states}\label{app:cls}

A CLS is a flat-band state confined to one plaquette (Fig.~\ref{fig:CLS}). Its amplitudes follow from destructive interference alone.
Let the CLS $\chi_{\mathbf r}$ have amplitudes $(-\alpha_b,+\alpha_b)$ on its big sites, the B and C sites of cell $\mathbf r$, and $(-\alpha_s,+\alpha_s)$ on its small sites, the B site of cell $\mathbf r-\mathbf y$ and the C site of cell $\mathbf r-\mathbf x$. On the A sites of cells $\mathbf r$ and $\mathbf r-\mathbf x-\mathbf y$ the two hops cancel by the opposite signs. On the A site of cell $\mathbf r-\mathbf x$, a weak bond meets a big site and a strong bond a small one, so $t(1-\delta)(-\alpha_b)+t(1+\delta)\alpha_s=0$, and likewise on cell $\mathbf r-\mathbf y$. With the normalization,
\begin{equation}
\alpha_{b,s}=\frac{1\pm\delta}{2\sqrt{1+\delta^2}},\quad
\alpha_b^2+\alpha_s^2=\frac12,\quad \alpha_b\alpha_s=\frac\eta4 ,
\end{equation}
so $\alpha_s=\eta/2\sqrt2+\mathcal O(\eta^3)$. Neighbouring CLSs share one site, big on one and small on the other, which gives the overlap $\braket{\chi_{\mathbf r}}{\chi_{\mathbf r\pm\mathbf n}}=\alpha_b\alpha_s=\eta/4$. In momentum space the overlap matrix is
\begin{equation}
S(\mathbf k)=\sum_{\mathbf r}e^{-i\mathbf k\cdot\mathbf r}\braket{\chi_{\mathbf 0}}{\chi_{\mathbf r}}=1+\frac\eta2(\cos k_x+\cos k_y).
\label{eq:S}
\end{equation}
It vanishes at $\mathbf k=(\pi,\pi)$ when $\eta=1$ ($\delta=0$), which is the band touching. For $\delta>0$, $S^{-1/2}$ is analytic, so exponentially localized Wannier functions exist and can be expanded in $\eta$.

The Fourier transform of the CLS is the flat-band Bloch vector. On the (A, B, C) orbitals, in the embedded convention with the orbitals at their positions, the flat band eigenstate is
\begin{equation}
\begin{gathered}
u(\mathbf k)\propto(0,-b_{\mathbf k},a_{\mathbf k}),\\
a_{\mathbf k}=\cos\frac{k_x}2-i\delta\sin\frac{k_x}2,\quad b_{\mathbf k}=\cos\frac{k_y}2-i\delta\sin\frac{k_y}2 ,
\end{gathered}
\label{eq:bloch}
\end{equation}
where $a_{\mathbf k}=\frac12[(1+\delta)e^{-ik_x/2}+(1-\delta)e^{ik_x/2}]$ contains, up to normalization, the two C amplitudes of $\chi_{\mathbf r}$, and $b_{\mathbf k}$ the two B amplitudes. The unnormalized vector has $|a_{\mathbf k}|^2+|b_{\mathbf k}|^2=(1+\delta^2)S(\mathbf k)$.

\subsection{Maximum-IPR Wannier function }\label{app:wannierIPR}

The CLSs are local but not orthogonal, so they cannot serve directly as the orbitals of a second-quantized Hamiltonian. In this subsection we combine them into orthonormal Wannier functions. Orthonormality does not uniquely fix the Wannier functions, as a gauge freedom remains \cite{marzari2012maximally}. We fix this freedom by requiring the electron--phonon interaction to be as local as possible. We carry out the construction to first order in $\eta$ to find the Wannier function of Eq.~\eqref{eq:wannier}.

With an orthonormal Wannier basis $\{w_{\mathbf r}\}$, the flat-band projector is $P_{jl}=\sum_{\mathbf r}w_{\mathbf r}(j)w^*_{\mathbf r}(l)$ and the projected annihilation operator is $\bar c_{j\sigma}=\sum_{\mathbf r}w_{\mathbf r}(j)d_{\mathbf r\sigma}$. The projected Hamiltonian~\eqref{eq:projected_hamiltonian} becomes
\begin{equation}
\begin{gathered}
H_{\rm FB}=\omega\sum_jb^\dagger_jb^\nodag_j+g\sum_{\mathbf r,\mathbf r'}\Phi_{\mathbf r\mathbf r'}\sum_\sigma d^\dagger_{\mathbf r\sigma}d^\nodag_{\mathbf r'\sigma},\\
\Phi_{\mathbf r\mathbf r'}=\sum_jx_j\,w^*_{\mathbf r}(j)\,w_{\mathbf r'}(j).
\end{gathered}
\label{eq:proj_density_and_hamiltonian}
\end{equation}

The diagonal elements $\Phi_{\mathbf r\mathbf r}$ couple the phonons to the occupations $N_{\mathbf r}$, and the off-diagonal ones give phonon-assisted hops with total weight
\begin{equation}
\begin{gathered}
\nu=\sum_{\mathbf r'\neq\mathbf r}\sum_j|w_{\mathbf r}(j)w_{\mathbf r'}(j)|^2=\tfrac12-\mathrm{IPR}(w_{\mathbf r}),
\end{gathered}
\end{equation}
where we used $\sum_{\mathbf r'}|w_{\mathbf r'}(j)|^2=P_{jj}=\frac12$ on the B and C sites, and $\mathrm{IPR}(w_{\mathbf r})=\sum_j|w_{\mathbf r}(j)|^4$ is the inverse participation ratio.
The unit cells form a square lattice: each cell $\mathbf r$ has four neighbours, $\mathbf r-\mathbf n$ and $\mathbf r+\mathbf n$ with $\mathbf n\in\{\mathbf x,\mathbf y\}$.

We need an orthonormal local basis in order to work with Eq. \eqref{eq:projected_hamiltonian}. Any translation-invariant combination of CLS can be written as
\begin{equation}
    w_\mathbf{r} = \frac{1}{\sqrt{N}} \sum_\mathbf{k} e^{-i \mathbf{k} \cdot \mathbf{r}} F(\mathbf{k}) \chi_\mathbf{k},
\end{equation}
where $F(\mathbf{k})$ is a function that combines CLSs in real space and has to be determined. The overlaps between two Wannier states are therefore $\braket{w_\mathbf{r}}{w_{\mathbf{r}'}} = N^{-1} \sum_\mathbf{k} e^{i \mathbf{k} \cdot (\mathbf{r}-\mathbf{r}')} \abs{F(\mathbf{k})}^2 S(\mathbf{k})$. Now, the $w_\mathbf{r}$ functions are orthonormal if the following condition is satisfied:
\begin{equation}
    \abs{F(\mathbf{k})}^2 S(\mathbf{k}) = 1.
    \label{eq:orth_cond}
\end{equation}
This fixes $\abs{F}$ but not the phase, as we expect since Wannier functions are not gauge invariant.

Since $S = 1 + \mathcal{O}(\eta)$, we look for a function $F$ that involves only the four nearest neighbours $\mathbf{e} = \{ \pm \mathbf x , \pm \mathbf y\}$:
\begin{equation}
    F(\mathbf{k}) = 1 + \sum_\mathbf{e} f_\mathbf{e}e^{i \mathbf{k} \cdot \mathbf{e}},
\end{equation}
with $f_\mathbf{e}$ weight on the site identified by $\mathbf{e}$. This means that $w_\mathbf{r} = \chi_\mathbf{r} + \sum_\mathbf{e} f_\mathbf{e} \chi_{\mathbf{r}-\mathbf{e}}$. To first order in $\eta$,
\begin{equation}
    \abs{F(\mathbf{k})}^2 S(\mathbf{k}) = 1 + \sum_\mathbf{e} \left( f_\mathbf{e} + f_{-\mathbf{e} } + \frac{\eta}{4} \right)e^{i \mathbf{k} \cdot \mathbf{e}} + \mathcal{O}(\eta^2),
\end{equation}
so Eq. \eqref{eq:orth_cond} requires $f_\mathbf{e} + f_{-\mathbf{e}} = - \frac{\eta}{4}$. If we call $x$ the weight on the two neighbours $\mathbf r-\mathbf n$ and $y$ the weight on the neighbours $\mathbf r+\mathbf n$, then
\begin{equation}
    w_{\mathbf r} = \chi_{\mathbf r} + x \sum_{\mathbf n} \chi_{\mathbf r-\mathbf n} + y \sum_{\mathbf n} \chi_{\mathbf r+\mathbf n}, \label{eq:ansatz}
\end{equation}
with $x + y = -\frac{\eta}{4}$. The orthonormality fixes only the sum of these two quantites, we fix the difference by minimizing the quantity $\nu = \sum_{\mathbf r' \neq \mathbf r} \sum_j \abs{w_{\mathbf r}(j) w_{\mathbf r'}(j)}^2$. This criterion differs from the Marzari--Vanderbilt criterion for the maximally localized Wannier functions which minimize the quadratic spread of the Wannier functions \cite{marzari2012maximally}. It instead coincides with the Pipek–-Mezey criterion of quantum chemistry \cite{pipek1989fast, jonsson2017theory}.

Let's define the weight of a bond:
\begin{equation}
    W_{\mathbf r\mathbf r'} = \sum_j \abs{w_{\mathbf r}(j) w_{\mathbf r'}(j)}^2. \label{eq:weight}
\end{equation}
$W$ is symmetric, and by translation and $x \leftrightarrow y$ mirror it is the same for all the four bonds, so
\begin{equation}
\begin{split}
    \nu &= \sum_{\mathbf n} W_{\mathbf r,\mathbf r-\mathbf n} + \sum_{\mathbf n} W_{\mathbf r+\mathbf n,\mathbf r} + \mathcal{O}(\eta^4)\\
    &= 4 W_{\mathbf r\mathbf r'} + \mathcal{O}(\eta^4).
\end{split}
    \label{eq:appendix_nu}
\end{equation}
Therefore we only need to compute the weight on one bond $W_{\mathbf r\mathbf r'}$, with $\mathbf r'=\mathbf r-\mathbf n$. We can plug in Eq. \eqref{eq:weight} the ansatz \eqref{eq:ansatz} in order to compute \eqref{eq:appendix_nu}. Keeping only the leading contribution in $\eta$, we resume how the Wannier wavefunction looks like on each site in Table \ref{tab:table_wannier_minimization}, where $j_{\mathbf r\mathbf r'}$ is the site shared by $\chi_{\mathbf r}$ and $\chi_{\mathbf r'}$ and $j'_{\mathbf r\mathbf r'}$ the other site of dimer $\mathbf r'$.

\begin{table}[H]
    \centering
    \begin{tabular}{llll}
\hline
site & $w_{\mathbf r}(j)$ & $w_{\mathbf r'}(j)$ & $w_{\mathbf r}(j)\,w_{\mathbf r'}(j)$\\
\hline
$j_{\mathbf r\mathbf r'}$ & $\chi_{\mathbf r}(j)+x\chi_{\mathbf r'}(j)$ & $\chi_{\mathbf r'}(j)$ & $\frac\eta4+\frac x2$\\
$j'_{\mathbf r\mathbf r'}$ & $x\chi_{\mathbf r'}(j)$ & $\chi_{\mathbf r'}(j)$ & $\frac x2$\\
B of cell $\mathbf r$ & $\chi_{\mathbf r}(j)$ & $y\chi_{\mathbf r}(j)$ & $\frac y2$\\
C of cell $\mathbf r$ & $\chi_{\mathbf r}(j)$ & $y\chi_{\mathbf r}(j)$ & $\frac y2$\\
\hline
\end{tabular}
    \caption{Recap of the terms in $\nu$. All other sites give products $\mathcal{O}(\eta^2)$, which we do not consider at this order of expansion.}
    \label{tab:table_wannier_minimization}
\end{table}

With $y = - \frac{\eta}{4} - x$,
\begin{equation}
\begin{split}
    W_{\mathbf r\mathbf r'}(x) &= \left( \frac{\eta}{4} + \frac{x}{2} \right)^2 + \frac{x^2}{4} + \frac{y^2}{2}.
\end{split}
\end{equation}
We minimize this quantity 
with respect to $x$
%
%
and find $x = - \eta /4$ and $y=0$. With this result, $W_{\mathbf r\mathbf r'} = \eta^2 / 32$, and $\nu = \eta^2 / 8$. The maximum-IPR Wannier funtion is then one-sided:
\begin{equation}
w_{\mathbf r} = \chi_{\mathbf r} - \frac\eta4 \sum_{\mathbf n} \chi_{\mathbf r-\mathbf n} + \mathcal \mathcal{O}(\eta^2),
\label{eq:w}
\end{equation}
which is Eq.~\eqref{eq:wannier}.
These functions are now orthonormal up to $\mathcal O (\eta^2)$, in fact, for $\mathbf r'=\mathbf r-\mathbf n$:
\begin{equation}
\begin{split}
    \braket{w_{\mathbf r}}{w_{\mathbf r'}} &= \braket{\chi_{\mathbf r}}{\chi_{\mathbf r'}} - \frac{\eta}{4} \braket{\chi_{\mathbf r'}}{\chi_{\mathbf r'}} =  \frac{\eta}{4} - \frac{\eta}{4} = 0.
\end{split}
\end{equation}
Their norm is $1 + \mathcal{O}(\eta^2)$, so the $d_{\mathbf r \sigma}$ operators are canonical to this order. Table \ref{tab:wannier_values} lists the amplitudes of the Wannier function on each cell. We use these values to evaluate $\Phi_{\mathbf r\mathbf r'}$ in Eq.~\eqref{eq:proj_density_and_hamiltonian}.

\begin{table}[H]
    \centering
    \begin{tabular}{lllll}
\hline
cell & $w_{\mathbf r}$ on (B, C) & & \\
\hline
$\mathbf r$ & $\frac1{\sqrt2}(-1,\,+1)$ & & core \\
$\mathbf r-\mathbf y$ & $\frac{\eta}{4\sqrt2}(-1,\,-1)$ & & tail\\
$\mathbf r-\mathbf x$ & $\frac{\eta}{4\sqrt2}(+1,\,+1)$ & & tail\\
all others\quad\,  & $\mathcal{O}(\eta^2)$ & & \\
\hline
\end{tabular}
    \caption{Amplitudes of the Wannier function centered on the cell $\mathbf r$, on the B and C sites of each cell, to first order in $\eta$.}
    \label{tab:wannier_values}
\end{table}

\subsection{Hamiltonian in the $\eta$ expansion}

We now evaluate the matrix elements $\Phi_{\mathbf r\mathbf r'}$ of Eq.~\eqref{eq:proj_density_and_hamiltonian} with the amplitudes of Table~\ref{tab:wannier_values}, expressing the phonons in each cell in terms of the in-phase and out-of-phase modes
\begin{equation}
\begin{gathered}
    b_{\mathbf r}^{\pm} = \frac{b_{\mathbf r,B} \pm b_{\mathbf r,C}}{\sqrt{2}}, \quad X_{\mathbf r}^{\pm} 
    = \frac{x_{\mathbf r,B} \pm x_{\mathbf r,C}}{\sqrt{2}}.
\end{gathered}
\label{eq:ph_modes_definition}
\end{equation}
introduced in Sec.~\ref{sec:model}. The diagonal elements involve only the core of the Wannier function,
\begin{equation}
\begin{gathered}
    \Phi_{\mathbf r\mathbf r} = \sum_{j=B,C} x_j \abs{w_{\mathbf r}(j)}^2 = \frac{1}{2} (x_{\mathbf r,B} + x_{\mathbf r,C}) = \frac{1}{\sqrt{2}} X^+_{\mathbf r},
\end{gathered}
\end{equation}
so that the occupations couple only to the in-phase mode, through $g/{\sqrt{2}} \sum_{\mathbf r} X^+_{\mathbf r} N_{\mathbf r}$.

Consider now the off-diagonal hop between two neighbours $\mathbf r$ and $\mathbf r+\mathbf n$. On cell $\mathbf r$ we have $w_{\mathbf r} = \chi_{\mathbf r}$ and $w_{\mathbf r+\mathbf n} = \chi_{\mathbf r+\mathbf n} -\frac{\eta }{4 } \chi_{\mathbf r}$. On the shared site $j_{\mathbf n}$, using $\chi_{\mathbf r+\mathbf n} \chi_{\mathbf r} = \alpha_s \alpha_b = \eta / 4$, we get $w_{\mathbf r+\mathbf n}(j_{\mathbf n}) w_{\mathbf r}(j_{\mathbf n}) = \eta / 8 $,
while on the other site of the cell $\mathbf r$, $j_{\mathbf n}'$, we have $\chi_{\mathbf r+\mathbf n} = 0$, so $w_{\mathbf r+\mathbf n}(j_{\mathbf n}') w_{\mathbf r}(j_{\mathbf n}') = - \eta / 8$.
All other products give terms $\mathcal{O} (\eta^2)$ and therefore are not included here. We define $\epsilon_{\mathbf n}=+1$ ($-1$) if the shared site is the B (C) site of cell $\mathbf r$, i.e.\ $\epsilon_{\mathbf x}=-1$ and $\epsilon_{\mathbf y}=+1$. Therefore the amplitude of this hop is opposite on the two sites of a cell. 
Then
\begin{equation}
\begin{split}
    \Phi_{\mathbf r+\mathbf n,\mathbf r} = \Phi_{\mathbf r,\mathbf r+\mathbf n} &= \epsilon_{\mathbf n} \frac{\eta}{4\sqrt{2}} X_{\mathbf r}^-.
\end{split}
\end{equation}

Putting all together, we obtain the projected Hamiltonian in the chosen Wannier basis, Eq.~\eqref{eq:dimer},
\begin{equation}
\begin{split}
H_{\rm FB}={}&\omega\sum_{\mathbf r,\pm}b^{\pm\dagger}_{\mathbf r}b^\pm_{\mathbf r}+\frac g{\sqrt2}\sum_{\mathbf r}X^+_{\mathbf r}N_{\mathbf r}\\
&+\tilde t\sum_{\mathbf r,\sigma}\sum_{\mathbf n}\epsilon_{\mathbf n}X^-_{\mathbf r}\big(d^\dagger_{\mathbf r+\mathbf n,\sigma}d_{\mathbf r\sigma}+{\rm h.c.}\big).
\end{split}
\label{eq:dimer2}
\end{equation}
with $\tilde t=\frac{g\eta}{4\sqrt2}$. The mode $X^-$ is never displaced and only assists hopping, like a Peierls mode, so the hop is not Franck-Condon suppressed by its own mode. This is the light-bipolaron mechanism of hopping-type phonons \cite{sous2018light}, here generated by quantum geometry: $\tilde t=g\sqrt{\gmin_{xx}/2}$, with $\gmin$ the minimal quantum metric.

\subsection{Quantum metric \label{sec:quantum_metric}}

The parameter $\eta$ controls the overlaps that make the pairs mobile, and it is also a measure of the quantum geometry of the flat band. The connection between the two is the pair mass. In the instantaneous limit the projected model is the attractive Hubbard model with uniform pairing ($P_{jj}=\frac12$), whose s-wave pair branch is known exactly~\cite{herzog2026many},
\begin{equation}
E_0(\mathbf Q) = - U + \frac12 M^{-1}_{ij} Q_i Q_j + \mathcal O (Q^4), \quad M^{-1}_{ij} = U\,\gmin_{ij}.
\label{eq:mass}
\end{equation}
Here $\gmin$ is the Brillouin-zone average of the quantum metric $g_{ij}(\mathbf k)=\frac12 {\rm Tr} \, \partial_i P(\mathbf{k}) \,\partial_j P (\mathbf{k})$ of $P(\mathbf k)=u(\mathbf{k}) u^\dagger (\mathbf{k})$ in the minimal embedding. In the Wannier basis the same pair hops through the overlap density $\pm \eta/8$ with $J = -U \sum_j( w_{\mathbf r+\mathbf n} w_{\mathbf r})^2 = -U \nu / 4$, so that $M^{-1}_{xx} = 2 |J| = U \nu/2$. The two pictures agree if $\mathrm{Tr}\,\gmin = \nu = \eta^2/8$ to leading order, which we now verify.

The metric $\bar g$ is not unique, because it depends on the positions assigned to the orbitals. Moving orbital $\alpha$ by $\mathbf s_\alpha$ changes $u_\alpha\to e^{-i\mathbf k\cdot\mathbf s_\alpha}u_\alpha$, which is a gauge transformation only if all $\mathbf s_\alpha$ are equal.
The metric calculated with the orbitals at their physical positions is the embedded metric $\gemb$, while the minimal metric $\gmin$ \cite{Huhtinen_2022} is computed by minimizing $\mathrm{Tr} \, \bar g$ over the positions.
Here only $\mathbf d=\mathbf s_{\rm C}-\mathbf s_{\rm B}$, the relative shift of C against B matters, since a common shift is a gauge transformation and A sites carry no weight in the flat band. Moreover, $\bar g_{xx}$ depends only on $d_x$ and $\bar g_{yy}$ only on $d_y$, so two components can be minimized separately. The $x\leftrightarrow y$ mirror, which exchanges B and C, gives $\gmin_{xx}=\gmin_{yy}$. The off-diagonal $\gmin_{xy}$ is evaluated at the same trace-minimizing positions.

Restricted to the B and C sites, the normalized eigenvector is $(-b,a)/n=e^{i\chi}\big(\cos\frac\theta2,\,e^{i\varphi}\sin\frac\theta2\big)$, so that the metric is that of a Bloch sphere, $g_{ij}=\frac14\big(\partial_i\theta\,\partial_j\theta+\sin^2\theta\,\partial_i\varphi\,\partial_j\varphi\big)$.
The polar angle, $\sin^2\frac\theta2=|a_{\mathbf k}|^2/(|a_{\mathbf k}|^2+|b_{\mathbf k}|^2)$, describes how the weight is shared between B and C. The azimuth angle $\varphi$ is their relative phase, and it depends on the embedding, so that $\partial_x\varphi = -\Phi(k_x) - d_x$, with
\begin{equation}
    \Phi(k_x) = \frac{\sqrt{1-\eta^2}}{2(1+\eta\cos k_x)}.
\end{equation}
In terms of $\eta$,
\begin{align}
g_{xx}(\mathbf k)={}&\frac{\eta^2\sin^2k_x\,(1+\eta\cos k_y)}{4(1+\eta\cos k_x)\big(2+\eta(\cos k_x+\cos k_y)\big)^2}\nonumber\\
&+\mathcal{W}(\mathbf k)\big(\Phi(k_x)+d_x\big)^2,\label{eq:gxx}
\end{align}
with
\begin{equation}
    \mathcal{W}(\mathbf{k})=\frac{(1+\eta\cos k_x)(1+\eta\cos k_y)}{\big(2+\eta(\cos k_x+\cos k_y)\big)^2}.
\end{equation}
The first term is the polar part, which measures how the weight is shared between B and C. The second is the phase part, weighted by $\mathcal{W}=\frac14\sin^2\theta\le\frac14$.
The embedded quantum metric is obtained for $d_x = 0$.  

Minimizing over $d_x$ gives the minimal metric
\begin{equation}
\begin{split}
\gmin_{xx}={}& \langle g_\theta\rangle + \langle \mathcal{W}(\mathbf{k}) \Phi^2(k_x) \rangle - \frac{\langle \mathcal{W} (\mathbf{k}) \Phi (k_x) \rangle^2}{\langle \mathcal{W} (\mathbf{k})\rangle} ,
\end{split}
\label{eq:gmin}
\end{equation}
with $\langle\cdot\rangle$ the BZ average and $g_\theta$ the first term of Eq.~\eqref{eq:gxx}. 
Expanding Eq.~\eqref{eq:gxx} in $\eta$, we find $\gmin_{xx} = \frac{\eta^2}{16}+\mathcal{O}(\eta^4)$. Together with $\gmin_{xx} = \gmin_{yy}$, this gives $\mathrm{Tr}\,\gmin = \nu = \eta^2/8$ to the leading order, as required to match the two pictures.

The off-diagonal element can be computed similarly from $g_{xy}=\frac14(\partial_x\theta\,\partial_y\theta+\sin^2\theta\,\partial_x\varphi\,\partial_y\varphi)$. We can employ the same minimization procedure as before, finding that the off-diagonal part is of higher order, 
\begin{equation}
    \gmin_{xy}=-\frac{\eta^4}{128}+\mathcal{O}(\eta^6),\qquad \frac{\gmin_{xy}}{\gmin_{xx}}=-\frac{\eta^2}8+\mathcal{O}(\eta^4).
    \label{eq:gmin_xy}
\end{equation}
In the pair model this corresponds to a diagonal pair hop along $\mathbf x-\mathbf y$. The principal axes of the mass tensor are $\mathbf x\pm\mathbf y$, with $M^{-1}_\pm=U(\gmin_{xx}\pm\gmin_{xy})$; the pair is sligthly lighter along $\mathbf x-\mathbf y$.

\begin{figure}[t]
    \centering
    \includegraphics[width=\linewidth]{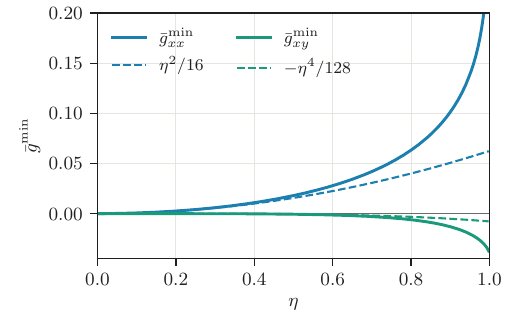}
    \caption{Matrix elements of the minimal quantum metric. Plot of the matrix elements $\gmin_{xx}$ and $\gmin_{xy}$ as functions of $\eta$, the solid lines are the exact numerical calculation of Eqs.~\eqref{eq:gmin} and~\eqref{eq:gmin_xy}, while the dashed lines their approximations.}
    \label{fig:qm_eta}
\end{figure}

These expansions are compared to the full quantum metric in Fig.~\ref{fig:qm_eta}. The leading order gives a good approximation up to $\eta\simeq0.5$, and closer to the band touching at $\eta=1$ it underestimates the metric.

\subsection{\label{app:inversion} The symmetry $\delta\to1/\delta$}

The projected model has a symmetry that maps $\delta$ to $1/\delta$, which is the same as mapping $\eta$ to $-\eta$. This symmetry explains why gauge-invariant quantities contain only even powers of $\eta$.

Under $\delta\to1/\delta$ the strong and weak hoppings become
\begin{equation}
t\Big(1+\frac1\delta\Big)=\frac t\delta(1+\delta),\quad t\Big(1-\frac1\delta\Big)=-\frac t\delta(1-\delta).
\end{equation}
All hoppings are thus multiplied by $1/\delta$, and every weak bond changes sign. The overall factor rescales the band energies but leaves the eigenvectors unchanged, and the flat band stays at zero energy. The sign can be gauged away because the inter-cell bonds connect the cells as a bipartite square lattice, and so the projected models at $\eta$ and $-\eta$ are gauge equivalent.

Observables are gauge invariant, and are therefore even functions of $\eta$. For the pair-model parameters $J$ and $V$ the results at $\mathcal O(\eta^2)$ have corrections only at $\mathcal O(\eta^4)$. Odd powers of $\eta$ appear in gauge-dependent quantities such as the Wannier functions, and through interband corrections.

\section{\label{app:LF} Lang-Firsov transformation}

The in-phase mode couples to the orbital occupations $N_{\mathbf r}$ and this coupling can be removed exactly. In this appendix we derive Eq.~\eqref{eq:HLF} through the Lang--Firsov transformation, together with the $\mathcal O(\eta^2)$ corrections to the coupled charges that give the static attraction between pairs.

We write the $X^+$ part of Eq.~\eqref{eq:dimer} as $H_+=\sum_{\mathbf r}\big[\omega b^{+\dagger}_{\mathbf r}b^+_{\mathbf r}+(g/\sqrt2)\,(b^+_{\mathbf r}+b_{\mathbf r}^{+\dagger})N_{\mathbf r}\big]$, with 
$N_{\mathbf r}=\sum_\sigma d^\dagger_{\mathbf r\sigma}d_{\mathbf r\sigma}$. The occupations $N_{\mathbf r}$ commute with $H_+$ and with each other, so in every occupation sector $H_+$ is a set of independent oscillators with a constant force $\lambda N_{\mathbf r}$. This is what makes the Lang-Firsov transformation exact. 
With $B_{\mathbf r}=b^{+\dagger}_{\mathbf r}-b^+_{\mathbf r}$ and
\begin{equation}
S=\gamma\sum_{\mathbf r}N_{\mathbf r}B_{\mathbf r},\qquad \gamma=\frac g{\sqrt2\,\omega}=\sqrt{\frac\beta2},
\end{equation}
so that $e^S$ is unitary and
\begin{equation}
e^Sb^+_{\mathbf r}e^{-S}=b^+_{\mathbf r}-\gamma N_{\mathbf r},\quad e^Sd^\dagger_{\mathbf r\sigma}e^{-S}=e^{\gamma B_{\mathbf r}}d^\dagger_{\mathbf r\sigma},
\end{equation}
while $N_{\mathbf r}$ and the $X^-$ modes are unchanged. The terms linear in $X^+_{\mathbf r}$ cancel, and with $g^2/2\omega=U/4$,
\begin{equation}
e^SH_+e^{-S}=\sum_{\mathbf r}\Big[\omega b^{+\dagger}_{\mathbf r}b^+_{\mathbf r}-\frac U4N_{\mathbf r}^2\Big].
\end{equation}
The $X^-$ hop acquires the factor $e^{\gamma(B_{\mathbf r+\mathbf n}-B_{\mathbf r})}=D_{\mathbf r+\mathbf n}(\gamma)D_{\mathbf r}(-\gamma)$, where $D(\alpha)=e^{\alpha B}$ is the displacement operator.
An electron that moves from $\mathbf r$ to $\mathbf r+\mathbf n$ takes its share $\gamma$ of the displacement with it: the cloud is removed from $\mathbf r$ and rebuilt on $\mathbf r+\mathbf n$.
The matrix elements of $D(\gamma)$ between oscillator number states are \cite{glauber1963coherent} 
\begin{equation}
\begin{split}
\bra{m}D(\gamma) \ket{0} &= e^{-\gamma^2/2} \frac{\gamma^m}{\sqrt{m!}},\\
\bra{0} D(\gamma) \ket{m} &= e^{-\gamma^2/2} \frac{(-\gamma)^m}{\sqrt{m!}} .
\end{split}
\end{equation}
Since a hop involves two modes, the probability that it leaves $M$ quanta behind is given by a Poisson distribution with parameter $2\gamma^2=\beta$, $P_M=e^{-\beta}\beta^M/M!$. 

So far we have assumed that the charge of an electron in $w_{\mathbf r}$ sits entirely in cell $\mathbf r$. At order $\eta^2$ this is no longer true, since $w_{\mathbf r}$ has amplitude $\pm\eta/(4\sqrt2)$ on the B and C sites of each cell $\mathbf r-\mathbf n$. Equal charge on B and C couples to the in-phase mode,
\begin{equation}
g\,\frac{\eta^2}{32}\,(x_{\mathbf r-\mathbf n,B}+x_{\mathbf r-\mathbf n,C})=\frac g{\sqrt2}\,\frac{\eta^2}{16}\,X^+_{\mathbf r-\mathbf n} ,
\end{equation}
and the weight $4\times\eta^2/32=\eta^2/8$ in the tails is missing from the electron's own cell. The charge that pushes on $X^+_{\mathbf r}$ is therefore
\begin{equation}
\label{eq:tilde_N_definition}
\begin{gathered}
\frac g{\sqrt2}\sum_{\mathbf r}X^+_{\mathbf r}\tilde N_{\mathbf r},\\
\tilde N_{\mathbf r}=\Big(1-\frac{\eta^2}8\Big)N_{\mathbf r}+\frac{\eta^2}{16}\sum_{\mathbf n}N_{\mathbf r+\mathbf n}\equiv\sum_{\mathbf r'}\lambda_{\mathbf r\mathbf r'}N_{\mathbf r'} .
\end{gathered}
\end{equation}
The $\tilde N_{\mathbf r}$ are functions of the occupations, so they commute with each other and with the $X^+$ part, and Lang--Firsov transformation stays exact with $N_{\mathbf r}\to\tilde N_{\mathbf r}$.

These corrections must be kept, because they enter at first order with size $\mathcal{O}(U\eta^2)$, the same order as the pair hop $J$. For a single pair they only shift the energy by a constant. With many pairs, the cross term $N_{\mathbf r}N_{\mathbf r+\mathbf n}$ in $\tilde N_{\mathbf r}^2$ couples neighbouring pairs and gives the static attraction in $V$ (Section~\ref{sec:manifold}).

In the hop exponent the spread charges give $\gamma\sum_{\mathbf s}(\lambda_{\mathbf s,\mathbf r+\mathbf n}-\lambda_{\mathbf s\mathbf r})B_{\mathbf s}=\gamma(B_{\mathbf r+\mathbf n}-B_{\mathbf r})+\mathcal{O}(\eta^2)$. The correction changes $J$ and $V$ only at $\mathcal{O}(U\eta^4)$ and is dropped in Eq.~\eqref{eq:HLF}, as are the $\mathcal{O}(\eta^2)$ single-electron hops, which also enter only at $\mathcal{O}(U\eta^4)$.

\section{The low-energy subspace}\label{app:pairhop}

In this appendix we derive the pair Hamiltonian~\eqref{eq:pair_hamiltonian} from the Lang--Firsov Hamiltonian of App.~\ref{app:LF} following a procedure of Refs.~\cite{han2020strong, freericks1993strong}. We first identify a low-energy pair manifold that is separated from the states with broken pairs by the binding energy, and then eliminate with Schrieffer--Wolff transformation the virtual processes in which a pair is broken. These processes allow the pairs to move, and interact with each other. Here we treat the phonon-assisted hop $\tilde t$ of the flat band together with the static hop $\tau$ of Eq.~\eqref{eq:Hsplit}, which is generated by a B--C splitting (Sec.~\ref{sec:dispersion}), since the two differ only in the energy of the intermediate state.

\subsection{Pair manifold}\label{sec:manifold}
After the Lang--Firsov transformation of App.~\ref{app:LF}, the Hamiltonian~\eqref{eq:HLF} can be split as $\tilde H = H_0 + H_{\tilde t}$, where
\begin{equation}
\begin{split}
H_0&=\sum_{\mathbf r}\Big[\omega\sum_\pm b^{\pm\dagger}_{\mathbf r}b^\pm_{\mathbf r}-\frac U4\tilde N_{\mathbf r}^2\Big],\\
H_{\tilde t}&=\tilde t\sum_{\mathbf r,\mathbf n,\sigma}\epsilon_{\mathbf n}X^-_{\mathbf r}\big(d^\dagger_{\mathbf r+\mathbf n,\sigma}d^\nodag_{\mathbf r\sigma}e^{\gamma(B_{\mathbf r+\mathbf n}-B_{\mathbf r})}+\mathrm{h.c.}\big).
\end{split}
\label{eq:H_LF}
\end{equation}
The static hop generated by the B--C energy splitting can be treated on an equal footing. After the Lang--Firsov transformation, it becomes
\begin{equation}
    H_\tau=\tau\sum_{\mathbf r,\mathbf n,\sigma}\epsilon_{\mathbf n}\big(d^\dagger_{\mathbf r+\mathbf n,\sigma}d^\nodag_{\mathbf r\sigma}e^{\gamma(B_{\mathbf r+\mathbf n}-B_{\mathbf r})}+\mathrm{h.c.}\big).
\end{equation}

Since $\tilde H + H_\tau$ conserves the electron number and the total spin, we can work in the sector with $N_\uparrow=N_\downarrow$, and everything below acts in this sector in the Lang--Firsov frame. Each orbital holds at most one pair, a spin singlet $P^\dagger_{\mathbf r}=d^\dagger_{\mathbf r\uparrow}d^\dagger_{\mathbf r\downarrow}$, with pair occupation $n_{\mathbf r}=\frac12N_{\mathbf r}\in\{0,1\}$. At zeroth order in $\eta$ the classical energy of an orbital is $-\frac U4N_{\mathbf r}^2=-\frac U4N_{\mathbf r}-\frac U2n_{\mathbf r\uparrow}n_{\mathbf r\downarrow}$. Two electrons have the energy $-U$ when they form a pair on one orbital, and $-U/2$ when they sit on different orbitals. The binding energy is $U/2=\beta\omega$, and for $T\ll U/2$ all electrons are paired.

For a configuration $\mathcal C$ of occupied orbitals, the pair states
\begin{equation}
\ket{\mathcal C}=\prod_{\mathbf r\in\mathcal C}P^\dagger_{\mathbf r}\ket0\otimes\ket{\rm vac}
\end{equation}
are eigenstates of $H_0$, with $\ket{\rm vac}$ the phonon vacuum in the Lang--Firsov frame. They span the pair manifold, with projector $\mathcal P = \sum_{\mathcal C} = \ket{\mathcal C } \bra{\mathcal C}$. With $\tilde N_{\mathbf r}=2[(1-\frac{\eta^2}8)n_{\mathbf r}+\frac{\eta^2}{16}\sum_{\mathbf n}n_{\mathbf r+\mathbf n}]$ and $n_{\mathbf r}^2=n_{\mathbf r}$,
\begin{align}
E_{\mathcal C}&=-\frac U4\sum_{\mathbf r}\tilde N_{\mathbf r}^2\label{eq:ES}\\
&=-U\Big(1-\frac{\eta^2}4\Big)\sum_{\mathbf r}n_{\mathbf r}-\frac{U\eta^2}8\sum_{\langle \mathbf r,\mathbf r'\rangle}n_{\mathbf r}n_{\mathbf r'}+\mathcal O(U\eta^4).\nonumber
\end{align}
The first term is the pair energy from the core, reduced because part of the charge sits in the tails. The second is the static attraction: neighbouring pairs displace the same $X^+$ mode in the same direction. At $\eta=0$ all configurations with the same number of pairs are degenerate, $E_0=-U|\mathcal C|$, and separated from the states with broken pairs by the binding energy $|E_b|=U/2=\beta\omega$.

\subsection{Schrieffer-Wolff transformation \label{app:SW}} 

The part of the Hamiltonian that moves electrons between orbitals is $H_1=H_{\tilde t}+H_\tau$, which contains both the phonon-assisted and the static hops.
We remove it perturbatively with a Schrieffer--Wolff transformation, generated by a block off-diagonal operators $T_1=-T_1^\dagger$:
\begin{equation}
    H_{\rm b}\equiv\mathcal P\,e^{T_1}\tilde He^{-T_1}\,\mathcal P .
\end{equation}
We choose $T_1$ such that $[H_0,T_1]=H_1$, which implies $\bra mT_1\ket{\mathcal C}=\bra mH_1\ket{\mathcal C}/(E_m-E_{\mathcal C})$ for eigenstates $\ket m$ of $H_0$ outside the pair manifold. To second order this gives $H_{\rm b}=\mathcal P(H_0+\frac12[T_1,H_1])\mathcal P$. The odd orders vanish, since each hop moves one electron to the other sublattice of cells, while in a pair state both electrons of every pair sit on the same orbital. Since $E_{\mathcal C}-E_0=\mathcal O(U\eta^2)$, replacing $E_{\mathcal C}$ by $E_0$ in the denominators changes $H_{\rm b}$ only at fourth order, and
\begin{equation}
\bra{\mathcal C'}H_{\rm b}\ket{\mathcal C}=E_{\mathcal C}\,\delta_{\mathcal C\mathcal C'}+\sum_{m}\!\frac{\bra{\mathcal C'}H_1\ket m\bra mH_1\ket{\mathcal C}}{E_0-E_m}.
\label{eq:SW_2}
\end{equation}

Acting on pair state, $H_1$ moves one electron of a pair on $\mathbf r$ to an empty neighbour $\mathbf r'$, onto an occupied orbital it vanishes by Pauli blocking. The intermediate state has two single electrons ($-U/4$ each) and $M=m_{\mathbf r}+m_{\mathbf r'}$ quanta of the $X^+$ modes of $\mathbf r$ and $\mathbf r'$. After a $\tilde t$ hop it also has one $X^-$ quantum, in the cell that holds the shared site. Hence
\begin{equation}
E_m - E_0 = \frac U2 + \varepsilon \omega + M \omega = \omega (\beta + \varepsilon + M),
\end{equation}
with $\varepsilon=1$ for $\tilde t$ and $\varepsilon=0$ for $\tau$. Mixed processes, with one $\tilde t$ and one $\tau$ hop, leave the $X^-$ quantum behind and do not return to the pair manifold, so the two channels add.

For $\tilde t$ the expansion parameter is small at every coupling, $\tilde t/\omega(1+\beta)=\frac\eta{4\sqrt2}\frac{\sqrt\beta}{1+\beta}\le\eta/8\sqrt2$. For $\tau$ it is $2\tau/U$ instead, so the dispersive band must be narrow compared with the binding energy. The second hop must restore the pair and, for $\tilde t$, reabsorb the $X^-$ quantum, so it acts on the same bond. Two processes are involved: the pair hop, in which the other electron follows, $P^\dagger_{\mathbf r'}P_{\mathbf r}$, and the return, in which the same electron goes back. With $D\equiv e^{\gamma(B_{\mathbf r'}-B_{\mathbf r})}=D_{\mathbf r'}(\gamma)D_{\mathbf r}(-\gamma)$ and summing over the two spins, a hop of amplitude $A\in\{\tilde t,\tau\}$ gives
\begin{equation}
\begin{split}
\sum_{m} & \!\frac{\bra{\mathcal C'}H_1\ket m\bra mH_1\ket{\mathcal C}}{E_0-E_m} = 2A^2\sum_{\mathbf r\in \mathcal C}\sum_{\mathbf r'\notin \mathcal C,\,\langle\mathbf r,\mathbf r'\rangle} \times\\
&\times\Big(\bra{\mathcal C'}P^\dagger_{\mathbf r'}P_{\mathbf r}\ket{\mathcal C}\,G_\varepsilon[D]+\delta_{\mathcal C\mathcal C'}\,G_\varepsilon[D^\dagger]\Big),
\end{split}
\label{eq:matrix_elements_2}
\end{equation}
where $G_\varepsilon[D]$ collects the matrix elements of the phonon cloud:
\begin{equation}
G_\varepsilon[D_2]\equiv-\frac1\omega\sum_{m_{\mathbf r},m_{\mathbf r'}}\frac{\bra{\rm vac}D_2\ket{m_{\mathbf r}m_{\mathbf r'}}\bra{m_{\mathbf r}m_{\mathbf r'}}D\ket{\rm vac}}{\beta+\varepsilon+M},
\label{eq:G[D]}
\end{equation}
with $D_2=D$ for the pair hop and $D_2=D^\dagger$ for the return.

\subsection{\label{app:matrix_elements} Phonon cloud matrix elements}

\begin{figure}
    \centering
    \includegraphics[width=\linewidth]{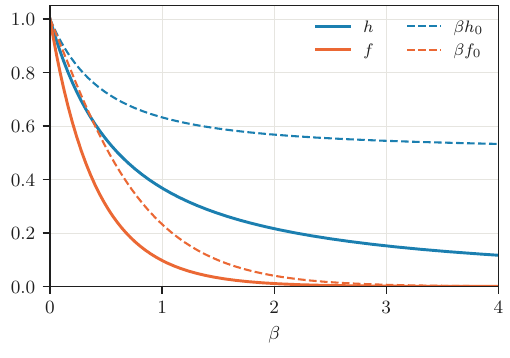}
    \caption{Retardation factors coming from pair hopping and return processes. The solid lines represent these factors in the flat band case, the dashed lines in the dispersive one.}
    \label{fig:f_and_h}
\end{figure}

The products of cloud matrix elements in Eq.~\eqref{eq:G[D]} are $e^{-2\gamma^2}(\mp\gamma^2)^{m_{\mathbf r}+m_{\mathbf r'}}/m_{\mathbf r}!m_{\mathbf r'}!$, with the upper sign for the pair hop, where both clouds move, and the lower sign for the return. Using $\sum_{m_{\mathbf r}+m_{\mathbf r'}=M}1/m_{\mathbf r}!m_{\mathbf r'}!=2^M/M!$, $2\gamma^2=\beta$ and $1/(\beta+\varepsilon+M)=\int_0^1x^{\beta+\varepsilon+M-1}{\rm d}x$,
\begin{align}
&G_\varepsilon[D]=-\frac{F_+(\beta,\varepsilon)}\omega,\quad
G_\varepsilon[D^\dagger]=-\frac{F_-(\beta,\varepsilon)}\omega,\label{eq:fh}\\
&F_\pm=\sum_{M\ge0}\frac{e^{-\beta}(-\beta)^M}{(\beta+\varepsilon+M)M!}=\int_0^1x^{\beta+\varepsilon-1}e^{-\beta(1\pm x)}{\rm d}x.\nonumber
\end{align}
The flat-band factors are $f=F_+(\beta,1)$ and $h=F_-(\beta,1)$, shown in Fig.~\ref{fig:f_and_h}, and the dispersive ones are $f_0=F_+(\beta,0)$ and $h_0=F_-(\beta,0)$. At large $\beta$ the pair hop is Franck--Condon suppressed, $f\simeq\sqrt{\pi/2\beta}\,e^{-2\beta}$ and $\beta f_0\simeq\sqrt{\pi\beta/2}\,e^{-2\beta}$, while the return is not, $h\simeq1/2\beta$ and $\beta h_0\to\frac12$. For $\beta\to0$, retardation does not affect any process, since $f,h\to1$ and $\beta f_0,\beta h_0\to1$.

For $\mathcal C\neq\mathcal C'$, Eq.~\eqref{eq:matrix_elements_2} with $A=\tilde t$ gives the pair hop $J=2\tilde t^2G_1[D]=-U\eta^2f/32$ on every bond. On the diagonal, a pair on $\mathbf r$ has $4-\sum_{\mathbf r'}n_{\mathbf r'}$ empty neighbours, each giving two returns of $\tilde t^2G_1[D^\dagger]=-U\eta^2h/64$. Together with Eq.~\eqref{eq:ES},
\begin{equation}
\begin{split}
H_{\rm b}={}&\epsilon_0\sum_{\mathbf r}n_{\mathbf r}+J\sum_{\langle \mathbf r,\mathbf r'\rangle}\big(P^\dagger_{\mathbf r}P^\nodag_{\mathbf r'}+{\rm h.c.}\big)\\
&+V\sum_{\langle \mathbf r,\mathbf r'\rangle}n_{\mathbf r}n_{\mathbf r'},
\end{split}
\label{eq:Hb}
\end{equation}
where
\begin{equation}
\begin{gathered}
J=-\frac{U\nu}{4}f(\beta),\quad V=-U\nu+\frac{U\nu}2h(\beta),\\
\epsilon_0=-U+U\nu\big[2-h(\beta)\big],\quad \nu=\frac{\eta^2}8,
\end{gathered}
\label{eq:J_appendix}
\end{equation}
which is Eq.~\eqref{eq:pair_hamiltonian}, with the single-pair energy $\epsilon_0$ absorbed in the chemical potential. In $V$, the first term is the static attraction and the second the blocked returns. The $P_{\mathbf r}$ commute on different orbitals and $(P^\dagger_{\mathbf r})^2=0$: they are hard-core bosons, and Pauli blocking is the hard-core constraint.

With $A=\tau$ and $\varepsilon=0$ the same counting gives $J\to J+J_{\rm d}$ and $V\to V+V_{\rm d}$, with
\begin{equation}
J_{\rm d}=-\frac{2\tau^2}{\omega}f_0(\beta),\qquad V_{\rm d}=\frac{4\tau^2}{\omega}h_0(\beta),
\label{eq:JdVd}
\end{equation}
where $V_{\rm d}$ again comes from the blocked returns, so there is no static attraction in this channel. For $\beta\to0$, $J_{\rm d}\to-4\tau^2/U$ and $V_{\rm d}\to8\tau^2/U=2|J_{\rm d}|$, the antiferromagnetic SU(2) point of the attractive Hubbard model with a weakly dispersive band \cite{han2020strong}.

\section{\label{app:pair_size}  Pair size}

The pair size of Sec.~\ref{sec:properties} has two parts: the quantum-geometric spread of the single electrons, present without phonons, and the spread of the relative coordinate within the band, which comes from virtual pair breaking and is controlled by retardation. We derive both and obtain Eq.~\eqref{eq:size_main_text}.

\subsection{Definitions and main equation for the pair size}

Take the singlet state $\Psi$ of one $\uparrow$ and one $\downarrow$ electron in the flat band with phonons, with positions $\mathbf r_{1,2}$ on the B and C sites. Its mean-square size is
\begin{equation}
\langle \Delta r^2 \rangle = \bra \Psi (\hat{\mathbf r}_1 - \hat{\mathbf r}_2)^2 \ket \Psi = \sum_{\mathbf r_1 \mathbf r_2} \rho(\mathbf r_1, \mathbf r_2) |\mathbf r_1 - \mathbf r_2|^2,
\label{eq:Delta_r2}
\end{equation}
with $\rho$ the pair distribution after tracing out the phonons. It depends on the embedding: as for the metric (App.~\ref{sec:quantum_metric}), we distinguish the embedded size and the minimal size $\langle\Delta r^2\rangle_{\rm min}$, minimized over orbital shifts. With $Q = 1 - P$ and the band position operator $\hat{\mathbf R} = P \hat{\mathbf r} P$, and since $Q_1 \Psi = Q_2 \Psi = 0$, inserting the resolution of the identity $1 = P_1 P_2 + Q_1 P_2 + P_1 Q_2 + Q_1 Q_2$ gives
\begin{equation}
\begin{gathered}
\langle \Delta r^2 \rangle = \Omega_1 + \Omega_2 + \langle( \hat{\mathbf R}_1 - \hat{\mathbf R}_2)^2 \rangle,\\
\Omega_i = \sum_\mu \|Q_i\hat r_{i\mu}\Psi\|^2 = \sum_{\mathbf k}n_i(\mathbf k)\,\mathrm{Tr}\,g(\mathbf k),
\end{gathered}
\label{eq:pair_size_2}
\end{equation}
where $n_i(\mathbf k)$ is the momentum distribution of electron $i$ and $g$ the metric in the same embedding as $\hat{\mathbf r}$. The last step uses $\Omega_i = \sum_\mu {\rm Tr}[\rho_i K_\mu^\dagger K_\mu]$ with $K_\mu = Q [\hat r_\mu,P]$, which is diagonal in crystal momentum with $\| K_\mu \psi_{\mathbf k} \|^2 = g_{\mu\mu}(\mathbf k)$. The first two terms are the quantum-geometric spread of the single electrons. The last is the spread of the relative coordinate within the band; it depends on the correlations between the electrons, and this is where retardation acts.

\subsection{\label{app:pair_size_Wannier} Pair size in Wannier representation}

Let us express the band position operator in the Wannier basis. With $P = \sum_{\mathbf r} \ket{w_{\mathbf r}} \bra{w_{\mathbf r}}$, it becomes
\begin{equation}
\begin{split}
    \hat{\mathbf{R}} = P \hat{\mathbf{r}} P ={}& \sum_{\mathbf r} \mathbf{R}_{\mathbf r} \ket{w_{\mathbf r}} \bra{w_{\mathbf r}}\\
    &+ \sum_{\mathbf r' \neq \mathbf r} \bm{\xi}_{\mathbf r\mathbf r'} \ket{w_{\mathbf r}} \bra{w_{\mathbf r'}},
\end{split}
    \label{eq:R_operator}
\end{equation}
where $\mathbf{R}_{\mathbf r} = \bra{w_{\mathbf r} } \hat{\mathbf{r}} \ket{w_{\mathbf r}} = \sum_j \mathbf{r}_j w_{\mathbf r}(j)^2$ is the center of the Wannier function and $\bm \xi_{\mathbf r\mathbf r'} = \bm \xi_{\mathbf r'\mathbf r} = 
\sum_j \mathbf{r}_j w_{\mathbf r}(j) w_{\mathbf r'}(j)$ are the off-diagonal matrix elements. Using Table \ref{tab:wannier_values} we can explicitly compute these products. In particular, $T_{\mathbf r\mathbf r'} = w_{\mathbf r} w_{\mathbf r'}$ to lowest order in $\eta$ is $T_{\mathbf r, \mathbf r- \mathbf y} = \frac{\eta }{8} (1,-1)$ in (B,C) subspace, and analogously $T_{\mathbf r, \mathbf r- \mathbf x} = \frac{\eta}{8} (-1,1)$. Therefore
\begin{equation}
\begin{split}
    \bm \xi_{\mathbf r,\mathbf r-\mathbf y} &= -\bm \xi_{\mathbf r,\mathbf r -\mathbf x} = \frac{\eta}{8} (\mathbf{r}_B - \mathbf{r}_C) = \frac{\eta}{16} (1,-1) ,
\end{split}
\end{equation}
and
\begin{equation}
    \abs{\xi_{\mathbf r\mathbf r'}}^2 = \frac{\eta^2}{64} \abs{\mathbf{r}_B - \mathbf{r}_C}^2 = \frac{\eta^2}{128}.
\end{equation}
These matrix elements determine the spread of the orbital within the band, $\mathrm{Var}(w_{\mathbf r}) = \bra{w_{\mathbf r}} \hat{\mathbf{R}}^2 \ket{w_{\mathbf r}} - \mathbf{R}_{\mathbf r}^2 = \sum_{\mathbf r' \neq \mathbf r}  \abs{\xi_{\mathbf r\mathbf r'}}^2 = \frac{\eta^2}{32}$. 
The value of this spread will be useful later.

Next we construct the pair state, using the split $\tilde H = H_0 + H_{\tilde t}$, and treating $H_{\tilde t}$ as a perturbation. For $H_0$ only, the wavefunction can be written as $\ket{\tilde \Psi^{(0)}} = N^{-1/2} \sum_{\mathbf r} P^\dagger_\mathbf{r} \ket{ 0 } \otimes \ket{\mathrm{vac}}$. $V$ changes the number of $X^-$ quanta by one, so $\bra{\tilde \Psi^{(0)}} H_t \ket{ \tilde \Psi^{(0)}} = 0$ and standard perturbation theory applies. With the generator $T_1$ of the Shrieffer--Wolff transformation of App.~\ref{app:SW}, the state becomes
\begin{equation}
    \ket{\tilde \Psi} = e^{-T_1} \ket{\tilde \Psi^{(0)}} = \ket{\tilde \Psi^{(0)}} -T_1  \ket{ \tilde \Psi^{(0)}} + \mathcal{O}(\eta^2),
\end{equation}
where the first order part 
\begin{equation}
    \ket{\tilde \Psi^{(1)}} \equiv -T_1  \ket{\tilde \Psi^{(0)}} = - \sum_m \frac{\bra{m} H_t \ket{\tilde \Psi^{(0)}}}{E_m - E_0} \ket{m}
\end{equation}
describes the configurations in which the pair is split. 

We need the probability of finding the pair split, $P_{\rm split} = \norm{\tilde \Psi^{(1)} }^2$, and we obtain it by comparison with the second-order correction for $H_0$:
\begin{equation}
\begin{split}
    P_{\rm split} &= \sum_m \frac{\abs{ \bra{m} H_t \ket{\tilde \Psi^{(0)}}}^2}{(E_m - E_0)^2},\\
    E^{(2)} 
    &= - \sum_m \frac{\abs{ \bra{m} H_t \ket{\tilde \Psi^{(0)}}}^2}{E_m - E_0}.
\end{split}
\end{equation}
If we shift the denominators as $E_m - E_0 \to E_m - E_0 + \lambda \omega$, then the derivative of the energy with respect to $\lambda$ gives the split weight: $P_{\rm split} = \omega^{-1} \partial_\lambda E_\lambda^{(2)}|_{\lambda=0}$.
From App.~\ref{app:matrix_elements} we have that $E_\lambda^{(2)} = - \frac{\beta \eta^2}{4} \omega (h_\lambda + f_\lambda)$, and therefore
\begin{equation}
    P_{\rm split} = \frac{\beta \eta^2}{4} [S_+ + S_-],
\end{equation}
where we have introduced the integrals
\begin{equation}
\begin{split}
    S_\pm &= \int_0^1 x^\beta (- \ln x) e^{- \beta (1\pm x)} \ dx ,
\end{split}
    \label{eq:S_1_S_2}
\end{equation}

To order $\eta^2$, the normalized state is $\ket{\tilde \Psi} = \sqrt{1 - P_{\rm split}} \, \ket{\tilde \Psi^{(0)}} + \ket{\tilde \Psi^{(1)}}$.
Transforming back to the original frame, $e^{-S}$ attaches the phonon cloud $\ket{\Phi_{\mathbf r}}=D_{\mathbf r}(-2\gamma)\ket0$ to the pair. We write the state as $\Psi = \Psi_P + \Psi_S$, with a paired and a split part
\begin{equation}
\begin{split}
    & \ket{\Psi_P} = \sqrt{(1 - P_{\rm split})/N} \sum_{\mathbf r} P^\dagger_{\mathbf r} \ket0 \ket{\Phi_{\mathbf r}}, \\
    & \ket{\Psi_S}=e^{-S}\ket{\tilde\Psi^{(1)}},
\end{split}
\end{equation}
where the clouds on different orbitals overlap as $\braket{\Phi_{\mathbf r}}{\Phi_{\mathbf r'}}=e^{-2\beta}$. Since $\ket{\Psi_S}$ contains one $X^-$ quantum, it does not interfere with $\ket{\Psi_P}$ in any electronic observable. The paired part has a uniform momentum distribution $n(\mathbf k)$, while the split part a normalized distribution $n_S(\mathbf k)$ of weight $P_{\rm split}$. Then
\begin{equation}
\Omega_1+\Omega_2=2\Omega_I+2P_{\rm split}\sum_{\mathbf k}n_S(\mathbf k)\big[\mathrm{Tr}\,g(\mathbf k)-\Omega_I\big],
\end{equation}
with $\Omega_I=\mathrm{Tr}\,\bar g$. With $\mathrm{Tr}\,g(\mathbf k)=\frac18-\frac\eta8(\cos k_x+\cos k_y)+\mathcal O(\eta^2)$ (embedded) and $\mathrm{Tr}\,g^{\rm min}(\mathbf k)=\frac{\eta^2}8+\mathcal O(\eta^3)$, the correction is beyond $\mathcal O(\eta^2)$, and
\begin{equation}
\begin{split}
\Omega_1+\Omega_2&=2\Omega_I=\frac14+\frac{3\eta^2}{16}+\mathcal O(\eta^3),\\
(\Omega_1+\Omega_2)_{\rm min}&=2\,\mathrm{Tr}\,\gmin=\frac{\eta^2}4+\mathcal O(\eta^4).
\end{split}
\label{eq:I}
\end{equation}
In the last term of Eq.~\eqref{eq:pair_size_2}, the diagonal part of $\hat{\mathbf R}$ cancels on a doubly occupied orbital, and
\begin{equation}
\begin{split}
\|(\hat{\mathbf R}_1-\hat{\mathbf R}_2)\Psi_P\|^2&=\frac{\eta^2}{16}(1-e^{-2\beta}),\\
\|(\hat{\mathbf R}_1-\hat{\mathbf R}_2)\Psi_S\|^2&=P_{\rm split}+\mathcal O(\eta^3).
\end{split}
\label{eq:E_P}
\end{equation}
The first of these vanishes in the minimal embedding. Collecting all these contributions, we obtain
\begin{align}
\langle\Delta r^2\rangle&=\frac14+\eta^2\Big[\frac3{16}+\frac{1-e^{-2\beta}}{16}+\frac\beta4(S_++S_-)\Big],\nonumber\\
\langle\Delta r^2\rangle_{\rm min}&=\frac{\eta^2}4\big[1+\beta(S_++S_-)\big],
\end{align}
where the minimal size is the result quoted in Eq.~\eqref{eq:size_main_text}.

\section{\label{app:split} Split phonons}

Sec.~\ref{sec:phonon_splitting} assigns different coupling constants and frequencies to different phonon modes. Here we present the generalized dressing functions and derive the resulting superconducting window. With frequencies $\omega_\pm$ and couplings $g_\pm$ for the $X^\pm$ modes, every term of Eq.~\eqref{eq:dimer} involves only one of the modes: the densities couple to $X^+$ and the hops to $X^-$. The Lang--Firsov transformation acts on $X^+$ only, so all static energies are proportional to $U_+$, and the binding energy is $U_+/2$. Since $X^-$ is never displaced, $\beta_-$ drops out of the pair model and enters only the parameter $\tilde t/\omega_-=\eta\sqrt{\beta_-}/4\sqrt2$, which controls the expansion. The intermediate state of App.~\ref{app:SW} costs $U_+/2+\omega_-+M\omega_+=\omega_+(\beta_++r+M)$, with $r=\omega_-/\omega_+$, and $1/(\beta_++r+M)=\int_0^1x^{\beta_++r+M-1}{\rm d}x$ gives the couplings
\begin{equation}
\begin{split}
f(\beta_+,r)&=r\int_0^1x^{\beta_++r-1}e^{-\beta_+(1+x)}{\rm d}x,\\
h(\beta_+,r)&=r\int_0^1x^{\beta_++r-1}e^{-\beta_+(1-x)}{\rm d}x,
\end{split}
\end{equation}
which reduce to $f$ and $h$ at $r=1$. The anisotropy is $\Upsilon=(h-2U_+/U_-)/f$, and the superconducting window is $2/(h+f)<U_-/U_+<2/(h-f)$; at $\beta_+=0.5$ and $r=1$ this is $2.3<U_-/U_+<8.1$.

\section{\label{app:disorder} Disorder}

\begin{figure}
    \centering
    \includegraphics[width=\linewidth]{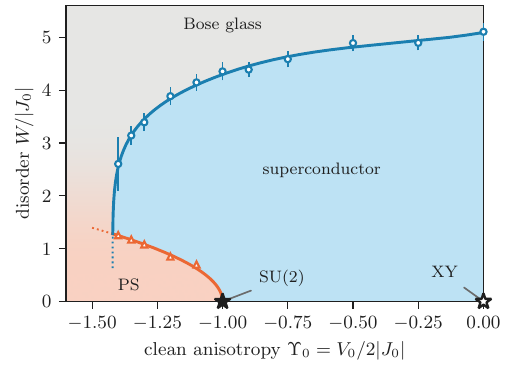}
    \caption{Ground-state phase diagram of the disordered pair model~\eqref{eq:xxz_dis} at half filling, against the anisotropy $\Upsilon_0=V_0/2|J_0|$ and the disorder $W$ in units of $|J_0|$, where $J_0$ and $V_0$ are the couplings of the clean system. Circles denote the superconductor--Bose-glass transition from the crossings of $\overline{\rho_s}L^2$ between $L=16$ and 24. Triangles: phase-separation boundary from the energy crossing at $L=24$. Lines are fits to the quantum Monte Carlo points; dotted parts continue them beyond the meeting point. Filled star: clean SU(2) point $\Upsilon_0=-1$; open star: clean XY point $\Upsilon_0=0$.}
    \label{fig:upsilon_W}
\end{figure}

This appendix describes the quantum Monte Carlo calculation for the disordered pair model~\eqref{eq:xxz_dis} and how it gives the phase diagram of Fig.~\ref{fig:beta-W-phase_diagram}.
We consider the disordered pair Hamiltonian~\eqref{eq:xxz_dis} with Gaussian distribution with standard deviation $\sigma=\sqrt2W$. We treat the couplings $J_0$ and $V_0$ of the clean model as independent parameters. We first derive a general phase diagram of Fig.~\ref{fig:upsilon_W}, and then include the retardation effects by modifying $J_0$ and $V_0$. The second-order inter-orbital disorder terms are negligible at $W\sim|J_0|\ll U$, and are dropped.

We use the stochastic series expansion (SSE) with directed loops \cite{sandvik1991quantum,sandvik2019stochastic}, validated against exact diagonalization on $4\times4$, on periodic $L\times L$ lattices with $L=12$, 16 and 24, with 160 disorder realisations, at half filling on average. The inverse temperature is $L^2/4|J_0|$, and the stiffness $\rho_s$ is measured from winding numbers.

The upper phase boundary is a second-order transition. At the transition, the disorder average $\overline{\rho_s}L^2$ is independent of $L$. We locate it at the crossing of the curves for $L=16$ and 24, which differs by less than $0.12|J_0|$ from the crossing for $L=12$ and 16. The critical field is $\sigma_c=7.2|J_0|$ at $\Upsilon_0=0$ and $6.2|J_0|$ at $\Upsilon_0=-1$, i.e.\ $W_c=\sigma_c/\sqrt2\approx5|J_0|$, nearly independent of $\Upsilon_0$ in the easy-plane window. On the easy-axis side it falls steeply, to $\sigma_c=4.4|J_0|$ and $3.7|J_0|$ at $\Upsilon_0=-1.35$ and $-1.4$.

The lower transition is a first-order transition, which appears once disorder energy outweighs the anisotropy energy from $\Upsilon_0$. We locate it where the energies of runs started from a polarized and from an in-plane state cross ($L=24$). It follows
\begin{equation}
-1-\Upsilon=0.26\,W^2/|J_0|^2,
\end{equation}
which is the $W^2$ law of the classical random-field argument, with the coefficient $0.26$ instead of the classical $0.38$. The two boundaries meet at $\Upsilon_0=-1.42$, $W=1.3|J_0|$. Figure~\ref{fig:upsilon_W} shows both boundaries against $\Upsilon_0$.

We calculate the phase diagrams Fig.~\ref{fig:beta-W-phase_diagram}a--b by including two effects from retardation: First, the retardation provides the clean easy-axis anisotropy $\Upsilon_0(\beta)$, and second, phonons dress $J_0(\beta)$ and $V_0(\beta)$, but not the static random potential. These effects decide where a given $\beta$ sits in the general phase diagram Fig.~\ref{fig:upsilon_W}.
Panel (a) of Fig.~\ref{fig:beta-W-phase_diagram} has only the flat-band channel, so the superconductor needs disorder, and it exists only up to $\beta=0.094$, $W=1.0\,U\nu/4$, where the two boundaries meet. Panel (b) adds the dispersive channel with $s=1$, so that $\Upsilon=0$ at $\beta\to0$. The clean system is then superconducting up to $\beta=0.54$, where $\Upsilon$ reaches $-1$, and with disorder the superconductor survives up to $\beta=0.68$. In both panels the upper boundary decreases with $\beta$ mainly through the Franck--Condon suppression of $|J|$.

\section{\label{app:interband}Interband corrections}

The projected theory ignores all processes involving the lower and upper electronic bands, assuming that the band gap $E_g=\delta\sqrt8\,t$ is large compared to other energy scales. Here we relax this assumption, and include interband processes to first order in $\xi = U/E_g$. In a generic flat band, virtual interband pair excitations break the SU(2) symmetry of the projected model and give rise to an easy-plane anisotropy \cite{tovmasyan2016effective}. In the Lieb lattice, at this order, they only contribute a phonon self-energy, which softens some of the phonon modes.

We write $H=H_0+V$, where $H_0=H_{\rm el}+H_{\rm ph}$ contains the non-interacting electrons and phonons, and $V=g\sum_jx_jn_j$. Since virtual interband excitation costs at least $E_g$, to first order in $1/E_g$ the phonon energies can be dropped from the virtual state energy, and
\begin{gather}
    H_{\rm eff}\approx PHP+PVGVP, \\
    G=Q\,(E_0-H_{\rm el})^{-1}Q,
\end{gather}
where $P$ projects on the states with filled lower band and empty upper band, $Q=1-P$, and $E_0$ is the electronic energy of the low-energy sector. 
The correction is quadratic in the displacements, $\delta H_{\rm eff}=g^2\sum_{ij}x_i\,[Pn_iGn_jP]\,x_j$, and the bracket contains two kinds of virtual processes. In the first kind, an electron is excited from the flat band into the upper band, or blocks the excitation of a lower electron into the flat band. These would act directly on the flat-band electrons, shifting their levels, adding new hops or changing their coupling to the phonons. They vanish by a selection rule given by the chiral symmetry of the Lieb lattice: the flat states and the operator $n_j$ are even under the chiral operator, while the resolvent $G$ of the non-flat band states is odd. There is therefore no direct contribution from the interband processes to the flat-band electrons.

There are, however, contributions that modify the phonons. In the second kind of process, a electron is excited from the lower band into the flat or the upper band and returns. These do not depend on the flat-band occupation, and the electronic part gives a number. Only the phonon operators remain, and the contribution to the effective Hamiltonian is $-U/E_g \sum_{ij} \omega x_i M_{ij} x_j$, where $M_{ij}$ is the static charge susceptibility of the lower band. All first-order effects are therefore contained in a phonon self-energy, which softens the phonons and lifts their degeneracy.

Near $\delta=1$ the lattice consists of weakly coupled B--A--C trimers, and the self-energy is that of a single trimer. The three phonon modes are the out-of-phase mode $X^-\propto x_B-x_C$, which softens to $\omega\sqrt{1-\zeta}$, where $\zeta=U/E_g$; the bond-charge mode $X^{\rm b}\propto 2x_A-x_B-x_C$, which softens to $\omega\sqrt{1-3\zeta/4}$; and the uniform mode $X^{0}\propto x_A+x_B+x_C$, which stays at frequency $\omega$.
Repeating Apps.~\ref{app:LF} and~\ref{app:pairhop} with the softened modes gives the pair model~\eqref{eq:pair_hamiltonian} with nearest-neighbour couplings only. To leading order in $\eta$ and first order in $\zeta$, its couplings are
\begin{equation}
\begin{gathered}
J=-\frac{U\nu}4f(\beta)\big[1+\zeta j_+(\beta)\big],\\
V=-U\nu\Big(1-\frac{15}{32}\zeta\Big)+\frac{U\nu}2h(\beta)\big[1+\zeta j_-(\beta)\big].
\end{gathered}
\label{eq:JV_interband}
\end{equation}
The static attraction is weakened because each trimer is polarized by the charge of its neighbour. The functions $j_\pm$ are the first-order interband coefficients of the dressing functions $f$ and $h$. 
With the averages $\langle F\rangle_\pm=\int_0^1F(x)\,x^\beta e^{-\beta(1\pm x)}{\rm d}x\big/\int_0^1x^\beta e^{-\beta(1\pm x)}{\rm d}x$ over the integrands of $f$ and $h$, they are
\begin{equation}
\begin{split}
j_\pm={}&\frac12\Big[1+\Big(1-\frac\beta2\Big)\langle-\ln x\rangle_\pm\\
&-\frac{3\beta}4\big(1\pm\langle x\rangle_\pm\big)\mp\frac\beta4\langle -x\ln x\rangle_\pm\Big],
\end{split}
\label{eq:f1h1}
\end{equation}
and equal $1$ at $\beta=0$.
The anisotropy at $\eta\to0$ is then shifted to
\begin{equation}
\Upsilon=\Upsilon_0(\beta)+\frac U{E_g}\,\Upsilon_1(\beta),\qquad
\Upsilon_1=\frac{\frac{15}{16}+h\,j_-}{f}-\Upsilon_0j_+,
\label{eq:Ups_interband}
\end{equation}
where $\Upsilon_0=(h-2)/f$ is the anisotropy of Eq.~\eqref{eq:pair_hamiltonian}. The result holds for $\omega\ll E_g$. At fixed $\omega/E_g$, the shift vanishes at $\beta\to0$, and at small $\beta$, where $\Upsilon_1\simeq\frac{47}{16}$,
\begin{equation}
\Upsilon\simeq-1+\Big(-4+\frac{47}8\frac\omega{E_g}\Big)\beta .
\end{equation}
The interband processes therefore reduce the easy-axis anisotropy from retardation, but they do not remove it. In the instantaneous limit, $\beta\to0$ at fixed $U$, the Holstein model reduces to the attractive Hubbard model on a bipartite lattice with equal on-site energies, whose $\eta$-pairing symmetry fixes $\Upsilon=-1$ exactly \cite{shen1993exact}, unlike in the generic flat band \cite{tovmasyan2016effective}.

By the same chiral selection rule, the B--C splitting $\Delta\mu$ of Sec.~\ref{sec:dispersion}, creates no direct electronic corrections. It does, however, polarize the lower band. The polarization displaces the out-of-phase mode $X^-$, which acts on the flat electrons as an additional splitting of the same sign, so that $\Delta\mu\to\Delta\mu(1+\zeta)$ and $\tau\to\tau(1+\zeta)$. Together with the first-order corrections to $J$ and $V$ and to the phonon dressing of $J_{\rm d}$ and $V_{\rm d}$, this lowers the edge of the superconducting window towards phase separation from $0.12t$ to $0.10t$, in agreement with the variational lattice calculation (Fig.~\ref{fig:Upsilon_vs_beta}b).

\section{\label{app:anderson_spin}Anderson pseudospins and Bogoliubov--de Gennes mean field}

In this appendix, we show that band-projected BdG with the Hartree term is the mean-field theory of the pair model at $\beta=0$, and compare the disordered mean-field solutions against those obtained with quantum Monte Carlo.

At $\beta=0$ the projected model is the attractive Hubbard model in the flat band. With on-site disorder $\epsilon_j$,
\begin{equation}
H=-U\sum_j\bar n_{j\uparrow}\bar n_{j\downarrow}+\sum_j\Big(\frac U2P_{jj}+\epsilon_j\Big)\bar n_j .
\label{eq:HP}
\end{equation}
The term $\frac U2P_{jj}\bar n_j$ comes from static Hartree interaction between the flat band electrons and the filled lower band.

We decouple the interaction locally in the pairing and Hartree channels, $\Delta_j=U\langle\bar c_{j\downarrow}\bar c_{j\uparrow}\rangle$ and $\Sigma^{\rm H}_j=-U\langle\bar n_{j,-\sigma}\rangle$, and define the band-projected Nambu pseudospin $\bar{\mathbf s}_j$, with $\bar s^x_j+i\bar s^y_j=\langle\bar c^\dagger_{j\uparrow}\bar c^\dagger_{j\downarrow}\rangle$ and $\bar s^z_j=\langle\bar n_{j\sigma}\rangle-\frac12P_{jj}$. Every site then sees the Nambu field $-U\bar{\mathbf s}_j+(\epsilon_j-\mu)\hat{\mathbf z}$, and the energy of a BdG state at fixed filling is
\begin{equation}
E=\sum_j\big[2\epsilon_j\bar s^z_j-U\,\bar{\mathbf s}_j\cdot\bar{\mathbf s}_j\big]+{\rm const}.
\label{eq:Esite}
\end{equation}
Without disorder, this mean-field energy is SU(2) symmetric, like the original Hamiltonian. All fillings are degenerate and the compressibility is infinite. The Hartree term supplies the $z$ component of the self-consistent field. Without it, the interaction energy would be artificially broken to $-U[(\bar s^x_j)^2+(\bar s^y_j)^2]$, and the compressibility would be ${\rm d}n_{\rm b}/{\rm d}\mu=1/2U$. The clean superfluid weight would not be affected by the omission.

Eq.~\eqref{eq:Esite} can be related to Eq.~\eqref{eq:xxzspin} by expressing the projected spins in terms of Wannier orbitals, $\bar{\mathbf s}_j=\sum_{\mathbf r}w_{\mathbf r}(j)^2\mathbf S_{\mathbf r}$, where $\mathbf S_{\mathbf r}$ is a local pseudospin mean-field vector. The energy~\eqref{eq:Esite} becomes
\begin{equation}
\begin{gathered}
E=\sum_{\mathbf r}\epsilon^+_{\mathbf r}S^z_{\mathbf r}-U\sum_{\mathbf r\neq\mathbf r'} K_{\mathbf r\mathbf r'}\,\mathbf S_{\mathbf r}\cdot\mathbf S_{\mathbf r'}+{\rm const},\\
K_{\mathbf r\mathbf r'}=\sum_jw_{\mathbf r}(j)^2w_{\mathbf r'}(j)^2 ,
\end{gathered}
\end{equation}
where $J_{\mathbf r\mathbf r'}=-U K_{\mathbf r\mathbf r'}$ and $V_{\mathbf r\mathbf r'}=2J_{\mathbf r\mathbf r'}$. To leading order in $\eta$, $ K_{\mathbf r\mathbf r'}=(\nu/4)\delta_{\langle \mathbf r\mathbf r' \rangle }$, and we obtain the classical energy of the spin model~\eqref{eq:xxz_dis} at $\beta=0$. BdG with the Hartree term is therefore the mean-field theory of the unretarded pair model.

\begin{figure}
    \centering
    \includegraphics[width=\linewidth]{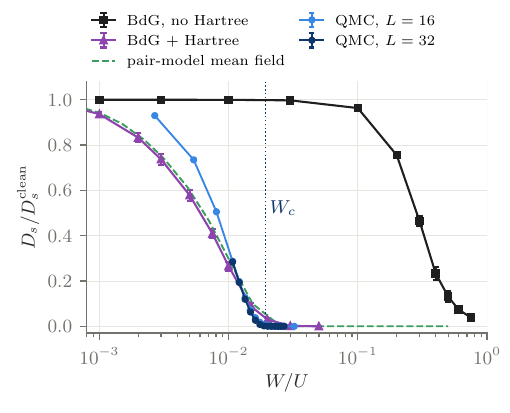}
    \caption{Superfluid weight against disorder at $\delta=0.7$ and $\beta=0$ relative to the clean value. BdG without the Hartree term (squares) and with it at fixed filling (triangles), both on three-band lattice of $10\times10$ cells with the same 8 disorder realisations, and the projected pair model mean-field at the SU(2) point $\Upsilon=-1$ on the same realisations (dashed). Circles: quantum Monte Carlo stiffness $\rho_s/\rho_s^{\rm clean}$ of the pair model at $\Upsilon=0$ for $L=16$ and 32, with $\sigma=\sqrt2W$ and $|J|=3.8\times10^{-3}U$. Dotted line: the superconductor--Bose-glass transition $W_c=5.1|J|$.}
    \label{fig:bdg_qmc}
\end{figure}

Disorder, retardation or any other effect that spoils $\eta$-pairing makes the mean-field solutions approximate. Figure~\ref{fig:bdg_qmc} compares the superfluid weight of the two BdG versions with quantum Monte Carlo for the pair model. Full three-band BdG with the Hartree term falls on the pseudospin mean field of the pair model on the same disorder realisations, and the superfluid weight collapses on the scale $|J|$. The quantum Monte Carlo stiffness vanishes on the same scale. Without the Hartree term the spurious compressibility keeps the pair density uniform, and the superfluid weight decreases only when $W$ becomes comparable to the pairing gap $U/2 \gg |J|$.

\section{\label{app:Gaussian} Variational approach}
In this appendix, we describe the variational approach used in the main text and in Ref.~\cite{companion}. The variational wave function is described by non-Gaussian state (NGS) ansatz~\cite{SHI2018245},
\begin{equation}
|\Psi\rangle=e^{-S}|F\rangle\otimes|\text{ph}\rangle,\qquad
S= \sum_{m,i}n_i \lambda_{im} P_{m}
\end{equation}
with $P=b^\dagger-b$. $|F\rangle$ is a spin-singlet fermionic Gaussian (HFB) state with 
$\rho_{ab}=\langle c^\dagger_{a\sigma}c_{b\sigma}\rangle$ and $\Delta_{ab}=\langle c_{a\downarrow}c_{b\uparrow}\rangle$. $|\text{ph}\rangle$ is a phonon
Gaussian state, a displaced and squeezed vacuum of every mode $m\in\{(+,\mathbf r),(-,\mathbf r),(B,\mathbf r)\}$, where $\mathbf r$ is the unit cell index and $+,-,B$ are the dimer, flatband and the sublattice-$B$-orbitals.
\begin{equation}
\begin{gathered}
|B\rangle=\prod_m D_m(\alpha_m)\,S_m(r_m)\,|0\rangle,\\
D_m(\alpha)=e^{\alpha(b_m^\dagger-b_m)},\qquad S_m(r)=e^{\frac r2(b_m^2-b_m^{\dagger2})},
\end{gathered}
\end{equation}
where $|0\rangle$ is the phonon vacuum, $b_m|0\rangle=0$, and $\alpha_m$, $r_m$ are real. The displacements $\alpha_m$ are free on
every mode; the squeezing takes one value per mode type ($r_+$, $r_-$, $r_B$). The two transformations act as
\begin{equation}
D^\dagger bD=b+\alpha,\qquad S^\dagger bS=b\cosh r-b^\dagger\sinh r ,
\end{equation}
so that in $|\text{ph}\rangle$
\begin{equation}
\begin{gathered}
\langle b_m\rangle=\alpha_m,\qquad\langle b_m^\dagger b_m\rangle=\alpha_m^2+\sinh^2r_m,\\
\langle e^{\lambda P_m}\rangle=e^{-\frac12\lambda^2e^{2r_m}} .
\end{gathered}
\end{equation}
The last relation follows from $S^\dagger PS=e^{r}P$ and $D^\dagger PD=P$: a positive $r$ squeezes the displacement
quadrature $b+b^\dagger$ and stretches $P$, and it is the quantity that enters the band narrowing below. Equivalently,
$|\text{ph}\rangle$ is the vacuum of the transformed operators $\beta_m=(b_m-\alpha_m)\cosh r_m+(b_m^\dagger-\alpha_m)\sinh r_m$. 

Since $S=\sum_{m,i}\Lambda_{mi}n_iP_m$, the transformation gives $b_m\to b_m-\sum_i\Lambda_{mi}n_i$ and
$c^\dagger_ac_b\to c^\dagger_ac_b\,e^{(\Lambda_a-\Lambda_b)\cdot P}$. Averaging over $|\text{ph}\rangle$ and, by Wick's theorem, over $|F\rangle$,
\begin{equation}
\begin{split}
E_{\rm var}={}&\omega\sum_m\big(\alpha_m^2+\sinh^2r_m\big)+2\sum_{ab}T_{ab}\rho_{ab}\\
&+\sum_{ij}W_{ij}\langle n_in_j\rangle ,
\end{split}
\end{equation}
\begin{align}
\begin{split}
T_{ab}&=\tilde t_{ab}\,e^{-\frac12\sum_me^{2r_m}(\Lambda_{ma}-\Lambda_{mb})^2}\\
&\quad+\delta_{ab}\,2\sum_m\alpha_m(g_mA_{ma}-\omega\Lambda_{ma}),
\end{split}\\
W&={\rm sym}\big[\omega\Lambda^{T}\Lambda-2(gA)^{T}\Lambda\big],
\end{align}
with $\langle n_in_j\rangle=4\rho_{ii}\rho_{jj}-2|\rho_{ij}|^2+2|\Delta_{ij}|^2$ ($i\ne j$), $\langle n_i^2\rangle=2\rho_{ii}+2\rho_{ii}^2+2|\Delta_{ii}|^2$.
$\tilde t$ contains the hopping, the stagger and the coupling to the undressed $b_-$ mode; $A_{mi}=1$ if orbital $i$
couples to mode $m$. 
$E_{\rm var}$ is minimized
self-consistently over $\rho$, $\Delta$ (with a chemical potential fixing the electron number), $\alpha$, $r$ and the clouds $\lambda_{im}$. 

The transformed Hamiltonian is split as
\begin{equation}
\begin{gathered}
\tilde H=e^{S}He^{-S}=H_0+V,\\
H_0=H_F+\omega\sum_m\beta_m^\dagger\beta_m ,
\end{gathered}
\end{equation}
where $H_F$ is the mean-field (HFB) Hamiltonian whose ground state is $|F\rangle$, with quasi-particle energies $e$, and
$\beta_m$ are the operators that annihilate $|B\rangle$. The reference state $|0\rangle=|F\rangle|B\rangle$ is the ground state of $H_0$ and
$\langle0|\tilde H|0\rangle=E_{\rm var}$, so the first correction is of second order,
\begin{equation}
E_2=-\sum_{x\ne0}\frac{|\langle x|V|0\rangle|^2}{E_x-E_0},
\end{equation}
where $|x\rangle$ are the excited eigenstates of $H_0$. The states with $n\ge1$ phonons give the boson-fluctuation term,
those with $n=0$ the screening term: $E=E_{\rm var}+E_2^{\rm bos}+E_2^{\rm scr}$. 

$H_0$ is diagonal in two sets of operators that annihilate the
reference state. For the phonons,
\begin{equation}
\begin{gathered}
\beta_m=(b_m-\alpha_m)\cosh r_m+(b_m^\dagger-\alpha_m)\sinh r_m,\\
\beta_m|B\rangle=0,\qquad[\beta_m,\beta_{m'}^\dagger]=\delta_{mm'},
\end{gathered}
\end{equation}
the original operator with the displacement and squeezing of $|B\rangle$ undone; $\beta^\dagger\beta$ counts phonons relative to the
variational state. For the electrons, the mean-field Hamiltonian of a spin-singlet paired state is
\begin{equation}
\begin{split}
H_F={}&\sum_{ab\sigma}(h_{ab}-\mu\delta_{ab})\,c^\dagger_{a\sigma}c_{b\sigma}\\
&+\sum_{ab}\big(\Delta_{ab}\,c^\dagger_{a\uparrow}c^\dagger_{b\downarrow}+{\rm h.c.}\big),
\end{split}
\end{equation}
where $h$ contains $T$ and the Hartree and Fock fields of $W$, and $\Delta$ is the pairing field from $W$ and $\kappa$.
Diagonalising the $2N\times2N$ matrix
\begin{equation}
\begin{gathered}
\begin{pmatrix}h-\mu&\Delta\\ \Delta^\dagger&-(h-\mu)^{T}\end{pmatrix}\begin{pmatrix}u_k\\v_k\end{pmatrix}=E_k\begin{pmatrix}u_k\\v_k\end{pmatrix},\\
E_k\ge0,
\end{gathered}
\end{equation}
gives the Bogoliubov quasi-particles (up to sign conventions)
\begin{equation}
\begin{gathered}
\gamma^\dagger_{k\uparrow}=\sum_a\big(u_{ak}c^\dagger_{a\uparrow}+v_{ak}c_{a\downarrow}\big),\qquad\gamma_{k\sigma}|F\rangle=0,\\
H_0=E_0+\sum_{k\sigma}E_k\gamma^\dagger_{k\sigma}\gamma_{k\sigma}+\omega\sum_m\beta^\dagger_m\beta_m .
\end{gathered}
\end{equation}
The eigenvectors with $-E_k$ and $+E_k$ are the occupied ($h$) and empty ($p$) Nambu vectors, so that
$e_p-e_h=E_k+E_{k'}$. The intermediate states are products of an electronic and a phonon excitation,
\begin{equation}
\begin{gathered}
|x\rangle=\gamma^\dagger_k\gamma^\dagger_{k'}|F\rangle\otimes\prod_m\frac{(\beta_m^\dagger)^{n_m}}{\sqrt{n_m!}}|B\rangle,\\
E_x-E_0=E_k+E_{k'}+n\omega,\quad n=\sum_mn_m ,
\end{gathered}
\end{equation}
since the fermion bilinears in $V$ create either no or two quasi-particles. Three relevant excited states occur:
\begin{center}\small\resizebox{\linewidth}{!}{\begin{tabular}{llll}\toprule
electrons&phonons&$E_x-E_0$&enters\\\toprule
two quasi-particles&$n\ge1$&$E_k+E_{k'}+n\omega$& $E_2^{\rm bos}$\\
none ($|F\rangle$)&$n\ge1$&$n\omega$& $E_2^{\rm bos}$\\
two quasi-particles&$n=0$&$E_k+E_{k'}$&screening term $E_2^{\rm scr}$
\end{tabular}}\end{center}

\subsection{Phase boundaries from two curvatures}

We locate the two instabilities of the uniform superconductor from the curvature of the energy. 
To detect phase separation, we solve the uniform paired state with two pairs fewer and two pairs more than half filling. The discrete second derivative 
\begin{equation}
D_2=\frac{N_c}{16}\Big[E(N_b+2)+E(N_b-2)-2E(N_b)\Big].
\end{equation}
measures the curvature of the energy as a function of the uniform pair density. If $D_2<0$, the energy is concave and the system phase separates.

For the checkerboard, we instead solve the paired state with a small checkerboard modulation of the pair density imposed,
$n_{\mathbf r}=\tfrac12+s_{\mathbf r}m/2$, with $s_{\mathbf r}=\pm1$ on the two sublattices of cells and $m=0.05$. The modulation is held fixed by a Lagrange
field, an onsite chemical potential, in the mean-field step, while the charge, displacements and pairing are otherwise free on every cell. The energy then takes the form
\begin{equation}
E(m)=E_0+N_c\,\frac K2\,m^2 .
\end{equation}
A negative curvature $K<0$ means that the energy is concave in the checkerboard pair density: the checkerboard forms.

\bibliography{bib}

\end{document}